\documentclass[amsmath,twocolumn,twocolappendix]{aastex702}
\graphicspath{{./}{Figures/}}
\usepackage{conventions}
\usepackage{math}
\usepackage{aas_macros}
\usepackage{booktabs}
\usepackage{color}
\definecolor{ForestGreen}{RGB}{34,139,34}

\begin{document}

\title{Fundamental Scaling Laws between Convection Zone and Coronal Currents in Solar Active Regions}

\author[0000-0003-4023-9887]{Craig D. Johnston}
\affiliation{Department of Physics and Astronomy,
George Mason University,
Fairfax, VA 22030, USA}
\affiliation{Heliophysics Science Division,
NASA Goddard Space Flight Center,
Greenbelt, MD 20771, USA}
\email[show]{cjohn44@gmu.edu, craig.d.johnston@nasa.gov}
\correspondingauthor{Craig D. Johnston}

\author[0000-0003-1522-4632]{Peter W. Schuck}
\affiliation{Heliophysics Science Division,
NASA Goddard Space Flight Center,
Greenbelt, MD 20771, USA}
\email{peter.schuck@nasa.gov}

\author[0000-0002-4459-7510]{Mark G. Linton}
\affiliation{Space Science Division,
Naval Research Laboratory,
Washington, DC 20375, USA}
\email{mark.g.linton.civ@us.navy.mil}
%
%
%
%
\begin{abstract}

Electric currents in the convection zone and corona shape the magnetic structure of the solar atmosphere, heat the plasma, and power explosive phenomena such as solar flares, filament eruptions, and coronal mass ejections.  
However, the origin of coronal currents in active regions and their relationship to convection zone currents remain poorly understood because these current systems have not previously been characterized separately.  
Here, \texttt{C}arl's (Gau\ss) \texttt{I}ndirect \texttt{C}oronal \texttt{C}urrent \texttt{I}mager (\CICCI{}) is applied to Solar Dynamics Observatory/Helioseismic and Magnetic Imager (SDO/HMI) vector magnetograms to separately measure the magnetic fields generated by convection zone currents, radial currents through the photosphere, and coronal currents.  
This analysis reveals that these three current systems are tightly coupled and that magnetic structures at 52 strong polarity inversion lines (PILs) across 20 active regions are observed in remarkably similar states.  
Here, strong PILs are defined as regions where the PILs generated by convection zone and coronal currents are spatially coherent and overlap.  
At all 52 strong PILs, coronal currents are parallel to convection zone currents, while the magnitudes of the magnetic fields generated by convection zone and coronal currents scale linearly with each other and with those generated by radial currents through the photosphere, revealing fundamental scaling laws between these current systems.  
Together, these measurements establish a physical connection between current systems below, through, and above the photosphere, providing observational evidence that coronal currents emerge from the convection zone into the corona through the bifurcation of magnetic flux ropes, with part of the current system emerging through the photosphere while the remainder remains submerged below the surface.  
These results also establish that strong magnetic shear along PILs arises naturally from the parallel alignment of convection zone and coronal currents.  
The universality of the observed linear scaling laws demonstrates that deterministic physical mechanisms govern the formation of active region structure.

\end{abstract}
%
%
%
%
%
%
%
%
\section{Introduction} \label{sec:intro}

Understanding the origin of electric currents in the solar corona is essential for explaining how energy is stored in active regions and subsequently released through heating, flaring, and eruptive activity. 
Two competing mechanisms have been proposed to explain the origin of coronal currents \citep[see, e.g.,][]{McClymont1989}: the emergence of current systems from the convection zone \citep{Matsumoto1993,Fan2001,Hotta2020,Leake2022,Chouliaras2025}, and the generation of coronal currents by photospheric motions that twist and shear an initially potential magnetic field \citep{Parker1972,Amari1996,Antiochos1999,Knizhnik2017b,Dahlin2025,Johnston2025b}.
Despite extensive theoretical and numerical investigations, the relative roles of these mechanisms remain uncertain.
A critical missing observational constraint is the physical relationship between current systems above and below the photosphere.

This Letter addresses this observational gap by applying \texttt{C}arl's \texttt{I}ndirect \texttt{C}oronal \texttt{C}urrent \texttt{I}mager \citep[\CICCI{};][]{Schuck2022} to vector magnetograms from the Solar Dynamics Observatory/Helioseismic and Magnetic Imager \citep[SDO/HMI;][]{Pesnell2012, Scherrer2012}.  
By separately measuring the magnetic fields generated by currents in the convection zone, radial currents through the photosphere, and currents in the corona, the \CICCI{} analysis directly probes the physical connection between current systems above and below the photosphere along strong polarity inversion lines (PILs).  
Here, strong PILs are defined as regions where the PILs generated by convection zone and coronal currents are spatially coherent and overlap.  
In particular, this Letter investigates (1) whether convection zone and coronal currents are systematically aligned across active regions and (2) whether the magnitudes of their associated magnetic fields are
tightly coupled in the photosphere.  
These measurements provide new observational constraints for distinguishing between flux emergence and photospheric driving as the primary mechanism responsible for the formation of coronal currents.

This Letter is organized as follows: Section~\ref{sec:Methods} briefly describes \CICCI{},  Section~\ref{sec:PILs} outlines the characterization of strong PILs with \CICCI{}, and Section~\ref{sec:chirality} presents the description and interpretation of the alignment of currents and magnetic chirality at strong PILs using \CICCI{}. 
Section~\ref{sec:Observations} describes the observations, and Section~\ref{sec:12297} presents a case study of the \CICCI{} properties of the strong PIL in NOAA Active Region (AR) 12297. 
This case study is augmented by detailed analyses of five additional active regions in the Appendix and a broader statistical analysis of 52 strong PILs spanning 20 active regions in Section~\ref{sec:Laws}. 
Finally, Section~\ref{sec:discuss} places the results in context and discusses their implications.
%
%
%
%
\section{Methods for Analyzing \\ Strong PILs with \CICCI{}}
\label{sec:Methods}

Recently, the development of \CICCI{} \citep{Schuck2022} has enabled the spherical decomposition of photospheric vector magnetograms into three topologically and physically meaningful magnetic field components: $\B=\BLT+\BGT+\BT$ \citep{Gauss1839,Backus1986,Schuck2022}, where $\rhat\cdot\BT=0$ and $\rhat$ denotes the radially outward unit normal vector. 
Each component physically originates from current systems in different regions of the solar atmosphere relative to the photosphere: $\BLT$ is the poloidal field generated by toroidal currents below the photosphere in the convection zone, $\BGT$ is the poloidal field generated by toroidal currents above the photosphere in the chromosphere, transition region, and corona (hereafter collectively referred to as ``coronal'' currents), and $\BT$ is the toroidal field generated by poloidal currents through the photosphere, i.e., $J_r\propto\rhat\cdot\grad\cross\BT$, which connect convection zone currents below with coronal currents above.
Thus, these three magnetic field components provide separate and unambiguous magnetic imprints of currents in the convection zone, radial currents passing through the photosphere, and currents in the corona.  
We use these magnetic imprints as indirect measurements of the corresponding current systems to probe their physical coupling observationally for the first time.
%
%
%
%
\subsection{Defining Strong PILs with \CICCI{}} 
\label{sec:PILs}

Convection zone and coronal current systems generate PILs in $\BLT$ and $\BGT$, respectively, that do not always spatially overlap \cite[]{Schuck2022}.  
When they do overlap, they indicate a strong PIL.  
We quantify the strength of a PIL using the weighting function
\begin{align}
    & W = W^< W^>, 
    \notag
    \\[4pt]
    & W^< = \exp
    \left[
    \frac{-(B^{<}_{\mathrm{P}r})^2}{\sigma_W^2\,\B_{\mathrm{P}\Surf}^<\cdot\B_{\mathrm{P}\Surf}^<}
    \right],
    \notag
    \\[4pt]
    & W^> = \exp
    \left[
    \frac{-(B^{>}_{\mathrm{P}r})^2}{\sigma_W^2\,\B_{\mathrm{P}\Surf}^>\cdot\B_{\mathrm{P}\Surf}^>}
    \right].
\end{align}
The corresponding $e$-folding scales of $B^{<}_{\mathrm{P}r}$ and $B^{>}_{\mathrm{P}r}$ in $W^<$ and $W^>$ are $\sigma_W\,B^{<}_{\mathrm{P}\Surf}$ and $\sigma_W\,B^{>}_{\mathrm{P}\Surf}$, respectively.
Here, the subscripts ``$r$'' and ``$\Surf$'' denote the radial and surface components, respectively.

Each weighting function approaches unity where the corresponding current system produces a PIL and decreases as the magnetic field becomes more radial away from the PIL. 
Thus, $W\approx1$ identifies regions where convection zone and coronal PILs spatially overlap.
We use $\sigma_W=0.5$ and apply $W$ to localize our analysis to these strong PILs.

Unlike previous empirical measures of PIL strength, $W$ is motivated by the electrodynamics of PIL formation and explicitly accounts for the convection zone and coronal current systems that produce PILs in the total radial magnetic field, $B_r=B_{\mathrm{P}r}^<+B_{\mathrm{P}r}^>$ with $B_{\mathrm{P}r}^<=0$ and $B_{\mathrm{P}r}^>=0$.  
Because $W$ depends on the relative orientations of the radial and surface magnetic field components rather than their absolute magnitudes, it does not require strong magnetic fields or impose arbitrary thresholds on magnetic field strength, PIL length, or area.

For each active region, strong PILs are selected by manually defining bounding boxes enclosing coherent regions with $W\approx 1$.  
The bounding boxes are chosen to capture the peak signals of the quantities analyzed while minimizing contamination from neighboring PILs.  
However, the results are not particularly sensitive to the precise choice of bounding boxes.
Using this procedure, 52 strong PILs are identified across 20 active regions.  
Details of these active regions, together with the coordinates of the bounding boxes defining each strong PIL, are listed in Table \ref{Table:ARs} in helioprojective angular coordinates.
%
%
%
%
\begin{figure*}
            \centering
            \includegraphics[width=\textwidth, trim = 0cm 0.cm 0cm 0.cm]{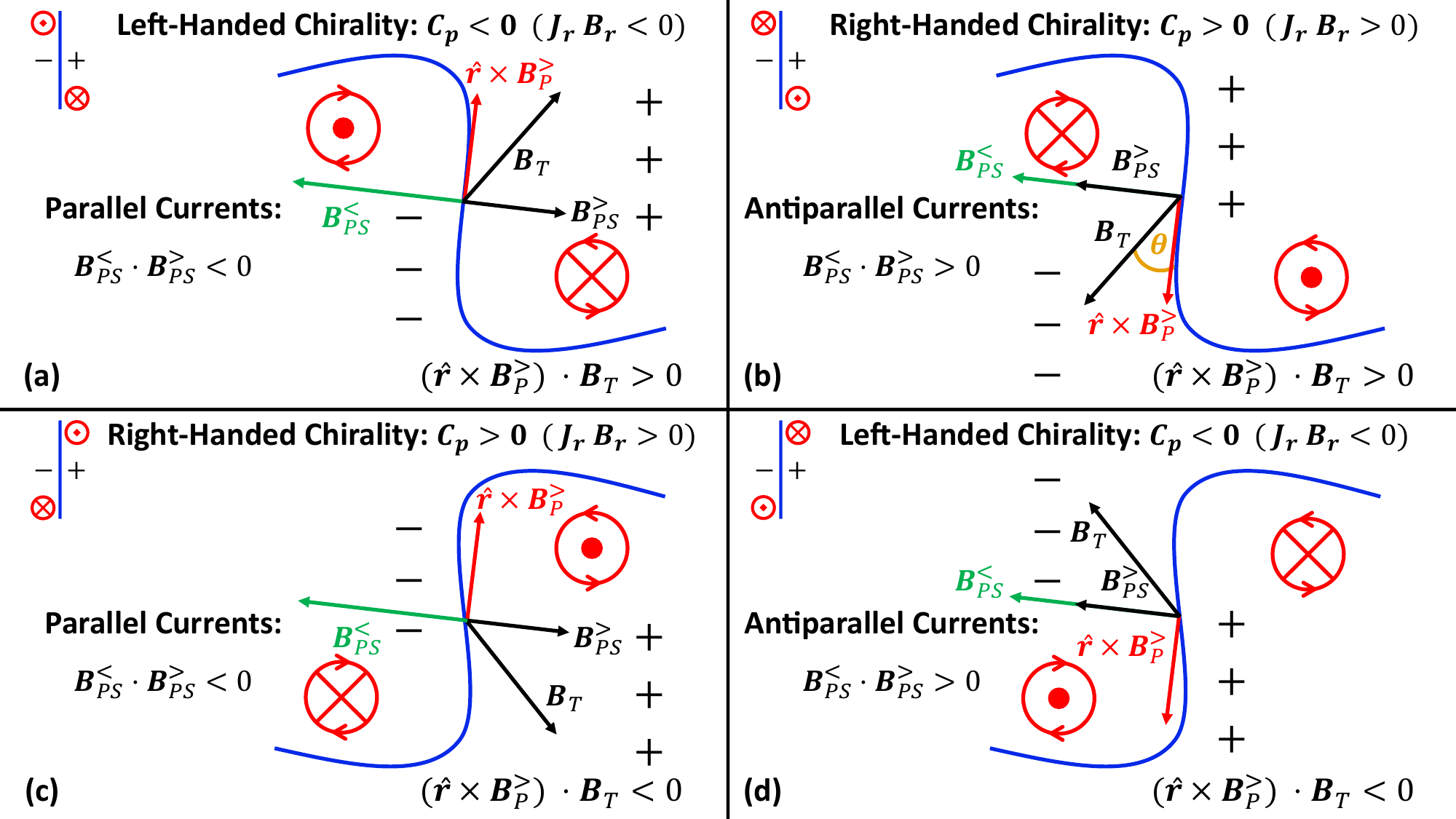}
            \caption{The four chiral configurations of coronal magnetic structures.
            Black positive and negative signs indicate the polarity of $B_{\mathrm{P}r}^<$, while solid blue lines mark the PILs.
            Red circles with dots (crosses) represent radial currents directed out of (into) the photosphere, with red arrows indicating the directions of the associated azimuthal currents. 
            Black arrows indicate the directions of $\BT$ and $\B_{\mathrm{P}\Surf}^{>}$, while green arrows indicate the direction of $\B_{\mathrm{P}\Surf}^{<}$. 
            See Appendix~\ref{app:chirality} for an explanation of the orange~$\theta$ in panel (b).
            Magnetic structures above strong PILs can exist in four chiral configurations, determined by whether the convection zone and coronal current systems are parallel (left column; panels (a) and (c)) or antiparallel (right column; panels (b) and (d)), and whether the chirality of the coronal magnetic field is left-handed (panels (a) and (d)) or right-handed (panels (b) and~(c)). 
            }
            \label{fig:Building_Blocks}
\end{figure*}
\subsection{Understanding the Alignment of Currents and \\ Magnetic Chirality at Strong PILs Using \CICCI{}}
\label{sec:chirality}

The \CICCI{} decomposition can be used to determine the relative alignment of current systems above and below the photosphere at strong PILs. 
This alignment, in turn, provides a direct physical explanation for the magnetic ``shear'' component of the total in-plane magnetic field $\B_\Surf$ and the angle of $\B_\Surf$ relative to the PIL. 
Here, the shear component is defined as the component of $\B_\Surf$ parallel or antiparallel to the PIL.
The \CICCI{} decomposition also provides a new metric for coronal magnetic chirality.
These insights are summarized in Figure~\ref{fig:Building_Blocks}, which represents the simplest possible current systems capable of explaining the \CICCI{} observations at strong PILs in the photosphere. 
This framework is then used to analyze active regions in Section~\ref{sec:Observations}.

In Figure~\ref{fig:Building_Blocks}, positive (negative) signs denote regions of positive (negative) magnetic polarity in the photosphere (assumed to be dominated by $B_{\mathrm{P}r}^<$), while solid blue lines mark the PILs of the total magnetic field.  
Red circles with dots (crosses) represent radial currents that leave (return back to) the photosphere, with the accompanying red arrows indicating the direction of the associated azimuthal currents.  
Black arrows show the directions of $\BT$ and $\B_{\mathrm{P}\Surf}^{>}$, whereas green arrows indicate the direction of $\B_{\mathrm{P}\Surf}^{<}$.  
In all four cases, the positive (negative) polarity lies on the right (left) of the PIL, such that the convection zone currents producing $\BLT$ are directed parallel to the PIL from north to south. 
%
%
%
%
\subsubsection{Alignment of Currents at Strong PILs}

The alignment of currents is intrinsically determined by the sign of $\B_{\mathrm{P}\Surf}^{<}\cdot\B_{\mathrm{P}\Surf}^{>}$ at strong PILs.  
As illustrated in Figure~\ref{fig:Building_Blocks}, $\B_{\mathrm{P}\Surf}^{<}\cdot\B_{\mathrm{P}\Surf}^{>}<0$ is caused by parallel coronal and convection zone currents (panels (a) and (c)), whereas $\B_{\mathrm{P}\Surf}^{<}\cdot\B_{\mathrm{P}\Surf}^{>}>0$ is caused by antiparallel currents panels (panels (b) and (d)).  
Near strong PILs, the radial magnetic fields $B_{\mathrm{P}r}^{<}$ and $B_{\mathrm{P}r}^{>}$ tend to reinforce ($B_{\mathrm{P}r}^{<}B_{\mathrm{P}r}^{>}>0$) in the photosphere for parallel currents and destructively interfere ($B_{\mathrm{P}r}^{<}B_{\mathrm{P}r}^{>}<0$) for antiparallel currents.

Thus, under ideal conditions, the sign of either $\B_{\mathrm{P}\Surf}^{<}\cdot\B_{\mathrm{P}\Surf}^{>}$ or $B_{\mathrm{P}r}^{<}B_{\mathrm{P}r}^{>}$ near a PIL can be used to determine the relative alignment of the convection zone and coronal current systems.
However, both radial components vanish at strong PILs, whereas the surface components are relatively large and are therefore less sensitive to the precise alignment of the current systems and more robust to noise.
Consequently, the surface components provide a more reliable diagnostic of current alignment at and near strong PILs.
In this study, the sign of $\B_{\mathrm{P}\Surf}^{<}\cdot\B_{\mathrm{P}\Surf}^{>}$ is used to distinguish between the parallel and antiparallel current systems shown in Figure~\ref{fig:Building_Blocks}.  
Note that, since $B_{\mathrm{P}r}^>\lesssim{B}_{\mathrm{P}r}^<$, the effect of $B_{\mathrm{P}r}^>$ is neglected on these panels in Figure~\ref{fig:Building_Blocks}.

Moreover, since the radial fields reinforce each other for parallel current systems and partially cancel for antiparallel current systems, definitions of strong PILs based on the strength \citep{Schrijver2007} or gradient \citep{Falconer2003} of the total radial field may introduce a selection bias against PILs caused by antiparallel currents.
However, $\B_{\mathrm{P}\Surf}^{<}\cdot\B_{\mathrm{P}\Surf}^{>}$ can be large and positive even when the total radial field is weak.
Therefore, the weighting function approach described in Section~\ref{sec:PILs} enables the identification of strong PILs caused by antiparallel current systems without introducing this selection bias.
%
%
%
%
\subsubsection{Magnetic Chirality of Strong PILs}
Applying the right-hand rule to radial currents in panel (a) of Figure~\ref{fig:Building_Blocks} shows that $\BT$ is directed with a component parallel to the PIL from bottom left to top right.  
Taking the cross product $\boldsymbol{\hat{r}\, \times \,} \B_{\mathrm{P}}^{>}$, gives the red arrow, which has a component parallel to $\BT$, resulting in $(\boldsymbol{\hat{r}\, \times \,} \B_{\mathrm{P}}^{>})\cdot\BT>0$ for the parallel current system with left-handed chirality ($J_r B_r<0$).
In contrast, for the parallel current system with right-handed chirality ($J_r B_r>0$; panel (c)), the vector $\boldsymbol{\hat{r}\, \times \,} \B_{\mathrm{P}}^{>}$ has a component antiparallel to $\BT$, resulting in $(\boldsymbol{\hat{r}\, \times \,} \B_{\mathrm{P}}^{>})\cdot\BT<0$.
The sign of $(\boldsymbol{\hat{r}\, \times \,} \B_{\mathrm{P}}^{>})\cdot\BT$ thus provides a new diagnostic for distinguishing between left- and
right-handed parallel current systems.  
Likewise, $(\boldsymbol{\hat{r}\, \times \,} \B_{\mathrm{P}}^{>})\cdot\BT$ can be used to distinguish between right- and left-handed antiparallel current systems, as illustrated in panels (b) and (d), respectively.
Therefore, by combining the sign of $\B_{\mathrm{P}\Surf}^{<}\cdot\B_{\mathrm{P}\Surf}^{>}$ with that of $(\boldsymbol{\hat{r}\, \times \,} \B_{\mathrm{P}}^{>})\cdot\BT$, both the relative direction of the current systems and the chirality of the coronal magnetic structure above a PIL can be determined unambiguously.

The quantity $(\boldsymbol{\hat{r}\, \times \,} \B_{\mathrm{P}}^{>})\cdot\BT$ is invariant under rotations but changes sign under parity and is therefore a pseudoscalar.
Furthermore, its sign also depends on the conventions used to define (1) the direction of $\boldsymbol{\hat{r}}$ and (2) the orientation of the cross product.
Here, we choose the conventions that $\rhat$ points radially outward in the photosphere and that the cross product represents a right-handed coordinate system.
Even with these conventions specified, $(\boldsymbol{\hat{r}\, \times \,} \B_{\mathrm{P}}^{>})\cdot\BT$ alone still cannot  unambiguously distinguish between the four chiral configurations shown in Figure~\ref{fig:Building_Blocks} because the correspondence between its sign and the handedness of the magnetic field depends on whether the convection zone and coronal currents are parallel or antiparallel.
However, normalizing $(\boldsymbol{\hat{r}\, \times \,} \B_{\mathrm{P}}^{>})\cdot\BT$ by the sign of the proper scalar
$\B_{\mathrm{P}\Surf}^{<}\cdot\B_{\mathrm{P}\Surf}^{>}$ gives the pseudoscalar
\begin{align}
    \mathcal{C}_\mathrm{p}
    =\frac{(\boldsymbol{\hat{r}\, \times \,} \B_{\mathrm{P}}^{>})\cdot\BT}
    {\mathrm{sgn}(\B_{\mathrm{P}\Surf}^{<}\cdot\B_{\mathrm{P}\Surf}^{>})},
    \label{eq:Cp}
\end{align}
which removes this ambiguity and provides a definite measure of the chirality of the coronal magnetic structure directly from photospheric observations. 
Here, the subscript $\mathrm{p}$ indicates that all measurements are made in the photosphere. 
Because the sign of $\B_{\mathrm{P}\Surf}^{<}\cdot\B_{\mathrm{P}\Surf}^{>}$ is invariant under parity, it anchors the sign of $(\boldsymbol{\hat{r}\, \times \,} \B_{\mathrm{P}}^{>})\cdot\BT$ to a specific magnetic configuration in Figure~\ref{fig:Building_Blocks}.
Thus, magnetic chirality can be determined unambiguously, with $\mathcal{C}_\mathrm{pccccc}<0$  corresponding to left-handed chirality (panels (a) and (d)) and $\mathcal{C}_\mathrm{p}>0$ to right-handed chirality (panels (b) and (c)).
The symmetry properties of $\mathcal{C}_\mathrm{p}$ and alternative diagnostics of magnetic chirality are discussed in detail in Appendix~\ref{app:chirality}.

In summary, each of the four chiral configurations shown in Figure~\ref{fig:Building_Blocks} is uniquely identified by the signs of $\B_{\mathrm{P}\Surf}^{<}\cdot\B_{\mathrm{P}\Surf}^{>}$ and $(\boldsymbol{\hat{r}\, \times \,} \B_{\mathrm{P}}^{>})\cdot\BT$.
Therefore, the four quadrants of scatter plots of these quantities correspond to the four chiral configurations, providing a direct observational diagnostic of both current alignment and magnetic chirality at strong PILs (see panel (a) in Figures~\ref{fig:AR12297_scatter}\,--\,\ref{fig:AR12673_scatter}).
$\mathcal{C}_\mathrm{p}$ combines these two quantities into a single, physically grounded metric for measuring coronal magnetic chirality.
%
%
%
%
\section{Observations} \label{sec:Observations}

The methodology described in Section~\ref{sec:Methods} is applied to the 720~s full disk vector magnetic field series (\texttt{hmi.B\_720s}) observed by SDO/HMI. 
The HMI instrument measures six narrowband (76~m\AA) filtergrams tuned to the magnetically sensitive Fe I line at 6173~\AA{}, with a spatial resolution of approximately $1''$ and a pixel sampling of $0.5''$. 
These filtergrams are used to produce calibrated $I$, $Q$, $U$, and $V$ Stokes parameters.  
The magnetic field vectors are then recovered from these Stokes parameters using the Very Fast Inversion of the Stokes Vector (VFISV) algorithm under the Milne--Eddington approximation \citep{Borrero2011,Centeno2014}.  
The $180^\circ$ azimuthal ambiguity is resolved using the minimum energy method in strong field regions \citep{Metcalf1994,Leka2009a} and a potential field disambiguation in weak field regions.  
The disambiguated vector fields are transformed into spherical coordinates and remapped onto a grid in helioprojective angular coordinates with a resolution of $\Delta\varphi\simeq0.022^\circ$ for the vector spherical harmonic decomposition used by \CICCI{} \citep[see][for further details]{Schuck2022}.  
To avoid further remapping interpolations, all data presented in this Letter remain on this helioprojective angular grid.  
Typical noise levels in the SDO/HMI 720~s vector magnetograms are approximately 10~G for the line-of-sight magnetic field and 100~G for the total magnetic field strength \citep{Hoeksema2014}.

This study investigates 20 of the most flare productive active regions during Solar Cycle 24 and the early phase of Solar Cycle 25, with an emphasis on regions that produced M- and X-class flares.
However, all strong PILs within these active regions were analyzed, regardless of their association with flares, to ensure that our sample spans a broad range of strong PILs, including $\sim20$ flaring and $\sim30$ nonflaring PILs. 
(These numbers are approximate because individual PILs cannot always be unambiguously associated with specific flares.)
A prototypical analysis of AR 12297 is presented below, with further examples shown in Figures~\ref{fig:AR12673_CICCI}\--\ref{fig:AR11302_CICCI} in the Appendix. 
This case study is followed in Section~\ref{sec:Laws} by a statistical analysis of the full sample of 52 PILs across the 20 active regions.
%
%
%
%
\subsection{Prototypical Case Study of AR 12297}
\label{sec:12297}

AR 12297 rotated around the eastern limb of the Sun on 2015 March 7 as a simple active region.
During its transit across the solar disk, the active region experienced rapid magnetic flux emergence and evolution in morphological complexity, producing 18 M-class flares and 1 X-class flare \citep{Hasegawa2023,Mitra2023}.
This active region was also the likely source of the CME that produced the St. Patrick's Day geomagnetic storm \citep{Wang2016,Balasis2019,Blanchfield2025}.
%
%
%
%
\subsubsection{Current System Characteristics}
\begin{figure*}
            \centering
            \includegraphics[width=0.84\textwidth, trim = 0cm 0.cm 0cm 0.cm]{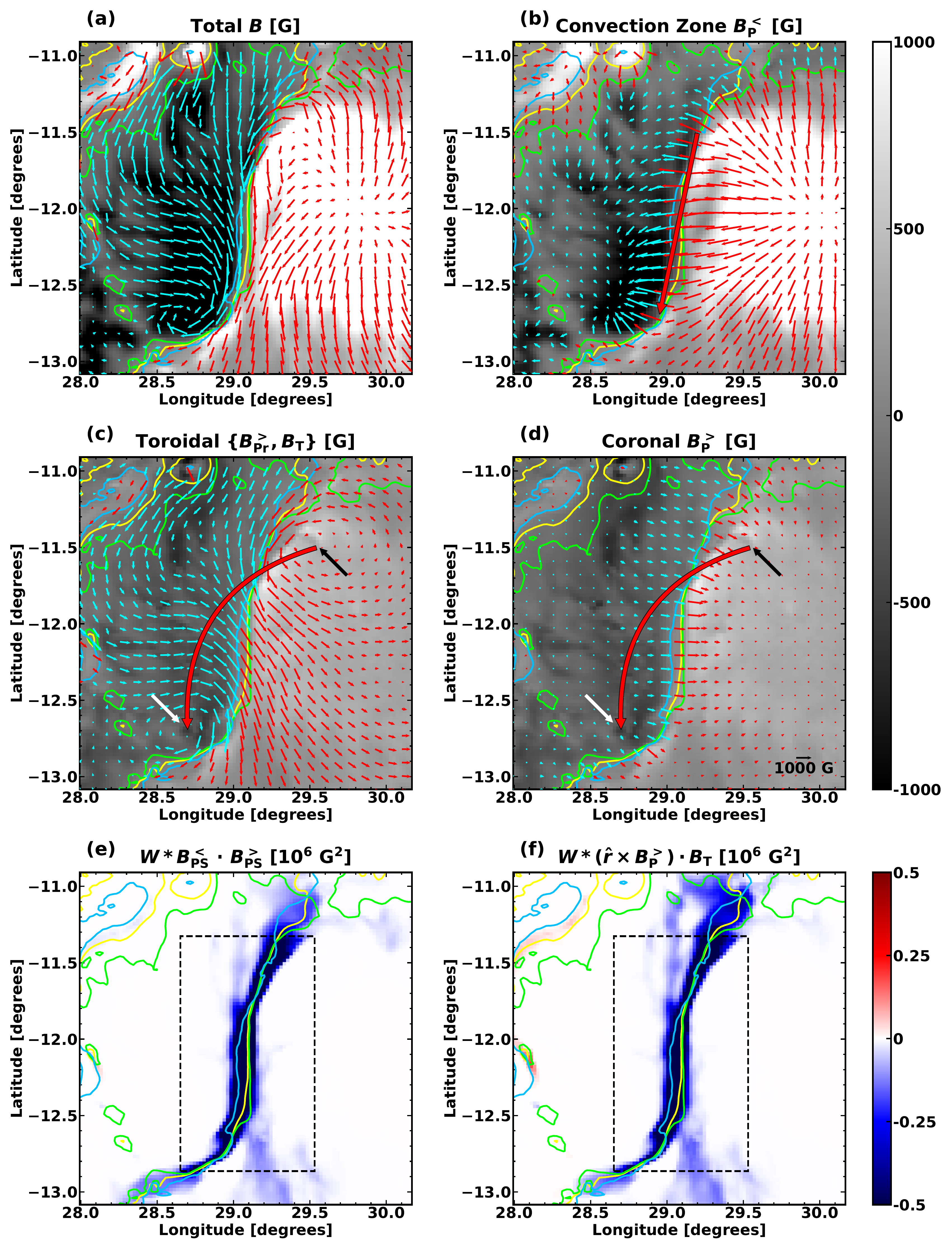}
            \caption{Current system characteristics and chirality of coronal magnetic structure in AR~12297 on 2015 March 15 at 18:47:57.117 TAI (International Atomic Time).
            Panels (a)–(d): \CICCI{} decomposition showing the observed vector magnetic field $\B$ (panel (a)) and its three components, $\BLT$ (panel (b)), $\left\lbrace B_{\mathrm{P}r}^{>},\BT\right\rbrace$ (panel (c)) and $\BGT$ (panel (d)). 
            Cyan (red) vectors indicate surface magnetic fields originating in negative (positive) radial magnetic polarities. 
            Yellow contours mark the PILs of $\B$, while green and blue contours mark the PILs of $\BLT$ and $\BGT$, respectively. 
            The long red arrows in panel (b) and panels (c)–(d) indicate the inferred directions of the convection zone and coronal current systems, respectively. 
            In panels (c) and (d), the black (white) arrows mark where the coronal current is inferred to leave (return back to) the photosphere, while the curvature of the red arrows is consistent with the coronal current system arching over the PIL.
            The dashed boxes in panels (e) and (f) indicate the bounding box enclosing the strong PIL, to which the quantities are localized using the weighting function $W$ defined in Equation~\eqref{eq:Cp}.
            Panel (e): the coronal current is parallel to the convection zone current ($\B_{\mathrm{P}\Surf}^{<}\cdot\B_{\mathrm{P}\Surf}^{>}<0$). 
            Panel (f): the coronal magnetic structure has a right-handed chirality ($\mathcal{C}_\mathrm{p}=(\boldsymbol{\hat{r}\, \times \,} \B_{\mathrm{P}}^{>})\cdot\BT/\mathrm{sgn}(\B_{\mathrm{P}\Surf}^{<}\cdot\B_{\mathrm{P}\Surf}^{>})>0$). 
            The close spatial agreement between the maps of $\B_{\mathrm{P}\Surf}^{<}\cdot\B_{\mathrm{P}\Surf}^{>}$ and $(\boldsymbol{\hat{r}\, \times \,} \B_{\mathrm{P}}^{>})\cdot\BT$ indicates a tight physical coupling between $\BLT$, $\BT$~and~$\BGT$.
            }
            \label{fig:AR12297_CICCI}
\end{figure*}
Figure~\ref{fig:AR12297_CICCI} shows the vector magnetic field $\B$~(panel~(a)) observed by SDO/HMI, together with $\BLT$ (panel (b)), the vector field $\left\lbrace{B}_{\mathrm{P}r}^{>},\BT\right\rbrace$ (panel (c)), and $\BGT$ (panel (d)) for AR 12297 on 2015 March 15, where ${B}_{\mathrm{P}r}^{>}=\rhat\cdot\BGT$.  
The superposition of the three field components shown in panels (b)–(d) reconstructs the total magnetic field observed by SDO/HMI in panel (a).  
The surface components $\B_\Surf$, $\B_{\mathrm{P}\Surf}^{<}$, $\BT$ and $\B_{\mathrm{P}\Surf}^{>}$ are colored according to the polarity of the local radial field, with cyan (red) vectors originating in negative (positive) polarities of $B_r$, ${B}_{\mathrm{P}r}^{<}$, ${B}_{\mathrm{P}r}^{>}$, and ${B}_{\mathrm{P}r}^{>}$, respectively.  
Because $\BT$ has no radial field, its surface field is shown together with the radial magnetic field generated by coronal currents, i.e., $B_{\mathrm{P}r}^{>}$. 
The yellow contours are the PILs of the total magnetic field $\B$, while the green and blue contours are the PILs of $\BLT$ and $\BGT$, respectively.  
The green and blue contours only overlap along strong PILs, as discussed in Section~\ref{sec:PILs}.

Applying the right-hand rule, the convection zone magnetic field $\BLT$ is consistent with a current system (indicated by the red arrow \textcolor{red}{$\rightarrow$}) below the photosphere that is directed parallel to the PIL from north to south.  
Similarly, the magnetic fields $\BT$ and $\BGT$ are consistent with a current system (denoted by the red arrow \textcolor{red}{$\curvearrowright$}) that leaves the photosphere at the black arrow, arches through the corona from north to south along the PIL, and returns back to the photosphere at the white arrow.  
This current system structure observed in AR 12297 is consistent with that inferred from the \CICCI{} analysis of AR 12673 \citep[][see also Figure~\ref{fig:AR12673_CICCI}]{Schuck2022}.  
These analyses establish a direct physical connection between $\BT$ and $\BGT$, providing observational evidence that these coronal currents are causally connected to radial currents passing through the photosphere in these active regions.  
Notably, the coronal current above the photosphere is also directed parallel to the convection zone current below it in both these active regions, suggesting the presence of a continuous current system of common origin spanning the convection zone, photosphere, and corona.

The fields $\BLT$ and $\BGT$ provide the first unambiguous diagnostic for distinguishing between parallel and antiparallel current systems (see Section~\ref{sec:chirality}).
Along the strong PIL in Figure~\ref{fig:AR12297_CICCI}, the surface components of $\BLT$ and $\BGT$ are antiparallel ($\B_{\mathrm{P}\Surf}^{<}\cdot\B_{\mathrm{P}\Surf}^{>}<0$), as evident in panels (b) and (d) and confirmed by the map of $\B_{\mathrm{P}\Surf}^{<}\cdot\B_{\mathrm{P}\Surf}^{>}$ shown in panel~(e). 
This PIL therefore provides conclusive observational evidence for a coronal current that is parallel to the convection zone current.
This naturally leads to the question, ``how frequently does the Sun produce magnetic structures caused by parallel currents at strong PILs?''
%
%
%
%
\subsubsection{Magnetic Chirality}

For the strong PIL in Figure~\ref{fig:AR12297_CICCI}, panels (a) and (c) show that the radial currents ($J_r$) producing $\BT$ leave (return back to) the photosphere where the radial magnetic field ($B_r$) leaves (returns back to) the photosphere.  
Consequently, $J_r$ and $B_r$ are parallel ($J_rB_r>0$), suggesting a right-handed chirality.  
The pseudoscalar $\mathcal{C}_\mathrm{p}$ along the photospheric PIL independently indicates the same handedness, with $\mathcal{C}_\mathrm{p}>0$ corresponding to right-handed chirality (see Section~\ref{sec:chirality}).
Here, the right-handed chirality is revealed from the \CICCI{} decomposition by combining the maps of $\B_{\mathrm{P}\Surf}^{<}\cdot\B_{\mathrm{P}\Surf}^{>}$ and $(\boldsymbol{\hat{r}\, \times \,} \B_{\mathrm{P}}^{>})\cdot\BT$ shown in panels (e) and (f), which together give {$\mathcal{C}_\mathrm{p}>0$}.  

The strong PIL in Figure~\ref{fig:AR12297_CICCI} therefore provides unambiguous observational evidence for parallel current systems with right-handed chirality, corresponding to panel~(c) of the four chiral configurations of coronal magnetic structures shown in
Figure~\ref{fig:Building_Blocks}. 
Furthermore, the striking correspondence in both  magnitude and spatial structure between the maps of $\B_{\mathrm{P}\Surf}^{<}\cdot\B_{\mathrm{P}\Surf}^{>}$ and $(\boldsymbol{\hat{r}\, \times \,} \B_{\mathrm{P}}^{>})\cdot\BT$ in Figure~\ref{fig:AR12297_CICCI} suggests a tight physical coupling between $\BLT$, $\BT$ and $\BGT$ (see~Section~\ref{sec:Laws}).
%
%
%
%
\subsection{Scaling Laws at Strong Polarity Inversion Lines: \\ Tightly Coupled Current Systems}
\label{sec:Laws}
\begin{figure*}[!t]
            \centering
            \includegraphics[width=\textwidth, trim = 0cm 0.cm 0cm 0.cm]{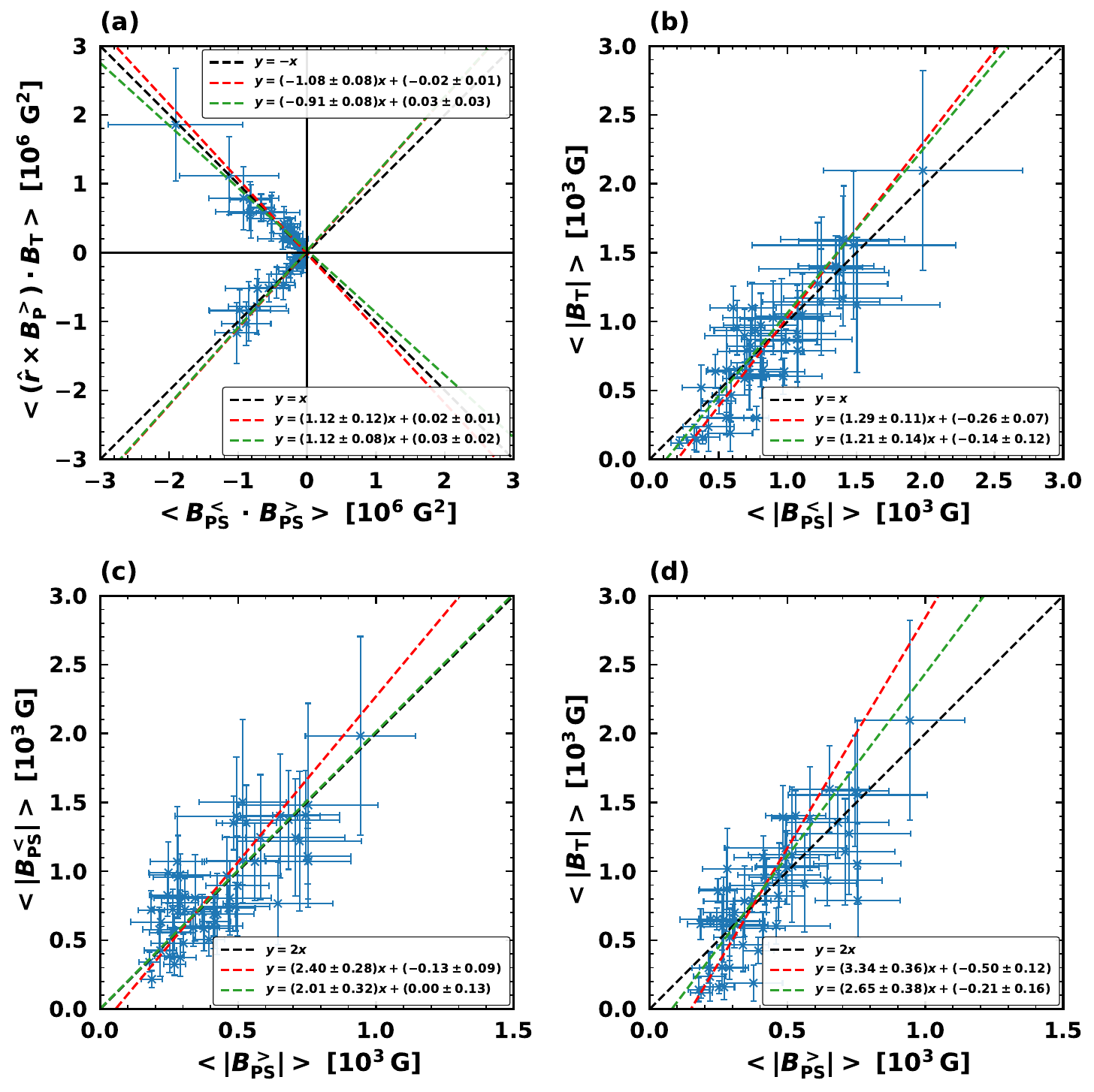}
            \caption{Tightly coupled current systems in solar active regions.
            Panel (a): convection zone currents ($\BLT$) are always parallel to coronal currents ($\BGT$).
            Panels (b)-(d): $\BLT$, $\BT$, and $\BGT$ all follow fundamental linear scaling relationships.
            Dashed red lines show the best-fitting relationships for all 52 PILs, whereas dashed green lines show the corresponding fits for the 35 strongest and most coherent PILs.
            Dashed black lines denote the simplified linear scaling relationships and serve as reference lines.
            }
            \label{fig:Correlations}
\end{figure*}
We are now in a position to determine how frequently the Sun produces parallel or antiparallel current systems with left- or right-handed chirality along strong PILs and to characterize the tight physical coupling between $\BLT$, $\BT$, and $\BGT$.
Figure~\ref{fig:Correlations} shows the relationships between the current systems associated with our sample of 52 strong PILs.
Panel (a) shows the relative directions of the current systems ($\B_{\mathrm{P}\Surf}^{<}\cdot\B_{\mathrm{P}\Surf}^{>}$) versus the handedness of the coronal magnetic structures ($(\boldsymbol{\hat{r}\, \times \,} \B_{\mathrm{P}}^{>})\cdot\BT$), while panels (b)–(d) show the corresponding relationships of convection zone currents ($\BLT$) and coronal currents ($\BGT$) with radial currents passing through the photosphere ($\BT$) and with each other.

Each quantity in Figure~\ref{fig:Correlations} was characterized by calculating weighted means over bounding boxes enclosing each PIL, with error bars representing the corresponding weighted standard deviations (see Appendix~\ref{app:means}).
Slopes were then fitted to the ensemble of weighted means.  
To verify that these ensemble relationships are representative of individual PILs, we also constructed scatter plots of the same quantities within each PIL and fitted linear relationships to the resulting data (see Appendix~\ref{app:ind_slopes} and Figures~\ref{fig:AR12297_scatter}\,--\,\ref{fig:AR12673_scatter}).
Although the fitted slopes vary between individual PILs, they are broadly consistent with those obtained from the ensemble of weighted means, indicating that our results are not artifacts of aggregation associated with Simpson's paradox.

Each quadrant of the $(\boldsymbol{\hat{r}\, \times \,} \B_{\mathrm{P}}^{>})\cdot\BT$ versus $\B_{\mathrm{P}\Surf}^{<}\cdot\B_{\mathrm{P}\Surf}^{>}$ plot shown in panel (a) of Figure~\ref{fig:Correlations} corresponds to the same quadrant of Figure~\ref{fig:Building_Blocks}, which illustrates the four chiral magnetic configurations.
Strikingly, the coronal currents are parallel to the convection zone currents in all analyzed PILs, demonstrating that only two of the four chiral cases commonly occur for strong PILs on the Sun, corresponding to panels (a) and (c) of Figure~\ref{fig:Building_Blocks}.  
This systematic alignment suggests a physical connection between current systems above and below strong PILs in the photosphere, consistent with a common origin.

The significance of this systematic alignment becomes clear when its implications for magnetic ``shear'' in the surface components $\B_\Surf$ along strong PILs are considered.
In the two left panels of Figure~\ref{fig:Building_Blocks}, which represent parallel current systems, the sum of the three surface magnetic field vectors produces a surface magnetic field at the PIL that is very closely aligned with the PIL, resulting in strong magnetic shear along the PIL.
This happens because the component of $\B_{\mathrm{P}\Surf}^{<}$ normal to the PIL nearly cancels the combined normal components of $\B_{\mathrm{P}\Surf}^{>}$ and $\BT$.
In contrast, in the two right panels, representing antiparallel current systems, the components of all three surface vectors normal to the PIL reinforce each other, and so the total surface magnetic field at the PIL is predominantly perpendicular to the PIL, producing at most a weak magnetic shear along the PIL.  
Thus, antiparallel currents, which were not observed at strong PILs in our dataset (and may occur only rarely), would produce only weak magnetic shear along the PIL, whereas parallel currents, which  dominate these observations of strong PILs, produce strong magnetic shear along the PIL, consistent with photospheric observations of filaments \citep[see, e.g.,][]{Martin1998,Hanaoka2017}.

These parallel current systems separate into two distinct populations occupying the two quadrants defined by $\B_{\mathrm{P}\Surf}^{<}\cdot\B_{\mathrm{P}\Surf}^{>}<0$ in panel~(a) of Figure~\ref{fig:Correlations}, corresponding to coronal magnetic
structures with right-handed ($(\boldsymbol{\hat{r}\, \times \,} \B_{\mathrm{P}}^{>})\cdot\BT<0$) and left-handed ($(\boldsymbol{\hat{r}\, \times \,} \B_{\mathrm{P}}^{>})\cdot\BT>0$) chirality.  
Remarkably, both populations follow unity slope relationships, revealing a one-to-one correspondence between $(\boldsymbol{\hat{r}\, \times \,} \B_{\mathrm{P}}^{>})\cdot\BT$ and $\B_{\mathrm{P}\Surf}^{<}\cdot\B_{\mathrm{P}\Surf}^{>}$.  
The exceptionally narrow clustering of all analyzed PILs around these relationships suggests that magnetic structures above strong PILs exist in highly similar states shaped by the current systems producing $\BLT$, $\BT$, and $\BGT$, whose magnitudes and directions must themselves be tightly correlated.

Panels (b)–(d) of Figure~\ref{fig:Correlations} reveal fundamental scaling laws between $\BLT$, $\BT$, and $\BGT$, confirming the tight correlations between the three causal current systems that generate these fields. 
These scaling laws are consistent with the spatial correspondence between the maps of $\B_{\mathrm{P}\Surf}^{<}\cdot\B_{\mathrm{P}\Surf}^{>}$ and $(\boldsymbol{\hat{r}\, \times \,} \B_{\mathrm{P}}^{>})\cdot\BT$ identified in the case study of AR 12297 (see Figure~\ref{fig:AR12297_CICCI}).
The magnitudes of the magnetic fields generated by convection zone and coronal currents scale linearly with each other, following $|\BLT|\approx 2|\BGT|$, and also scale linearly with the magnetic field generated by radial currents passing through the photosphere, such that $|\BT| \approx |\BLT|$ and $|\BT| \approx 2|\BGT|$.  
These robust correlations across all analyzed strong PILs (see Table \ref{Table:Correlations}) provide observational evidence that these coronal currents in solar active regions originate from current systems in the convection zone and they remain physically connected to their source convection zone currents after emerging into the corona.  
The strict linearity of the relationships between these current systems indicates that the observed scaling laws are driven by deterministic physical mechanisms.

The strongest linear correlation is found between $\BLT$ and $\BT$, followed by $\BT$ and $\BGT$, and finally by $\BLT$ and $\BGT$ (see Table \ref{Table:Correlations}).
This ordering suggests that radial currents passing through the photosphere ($\BT$) act as the control parameter governing the location of individual active regions along the observed linear scaling relations.
Radial currents through the photosphere therefore provide a critical observational constraint that any viable theory of active region emergence and evolution must explain.
%
%
%
%
\section{Discussion} \label{sec:discuss}

For the emergence of a twisted magnetic flux rope \citep{Fan2001,Manchester2004,Archontis2012}, a relationship between $\BLT$, $\BT$, and $\BGT$ in individual observations is expected to arise naturally because these fields are each generated by a fraction of the flux rope currents as the magnetic structure partially emerges through the photosphere and into the corona.  
In particular, the alignment of current systems above and below the photosphere already points to their common origin.  
Indeed, our \CICCI{} analysis of the emergence of twisted magnetic flux ropes in previous numerical simulations \citep{Leake2022} supports our interpretation that the \CICCI{} signatures observed here result from the partial emergence and bifurcation of a twisted flux rope and that the photospheric magnetic imprints are caused by current systems in the convection zone and corona consistent with the Biot-Savart law \citep{Leake2027}.
However, the striking linear scaling laws between $\BLT$, $\BT$, and $\BGT$ also reveal a systematic partitioning of current systems above and below the photosphere that depends on the strength of the current generated in the convection zone, suggesting a fundamental criterion governing the emergence process that produces these relationships (P. W. Schuck et al., in preparation).
Furthermore, the tight coupling between $\BT$, generated by radial currents through the photosphere, and $\BLT$, generated by currents in the convection zone, places an important constraint on the emergence of current systems that form solar active regions with strong PILs.
Any realistic model must reproduce the observed scaling laws between the magnetic field components at the photospheric $\tau=1$ surface.

An alternative photospheric driving paradigm proposes that the coronal magnetic field emerges in a near potential state, with coronal currents subsequently driven by tangential displacements of the magnetic field footpoints in the photosphere \citep{Parker1972}.
This paradigm assumes that the evolution of the normal component of the magnetic field can be imposed at any time to drive coronal evolution and that the backreaction of the corona on the photosphere and subphotospheric layers can be neglected \citep{Aly2007}.  
However, this scenario is at odds with observations of magnetic fields emerging with current systems \citep{Leka1996,Duan2024} and with \CICCI{} analyses showing that approximately 40\% of the photospheric radial magnetic field is generated by coronal currents in AR 12673 \citep{Schuck2022}.
The photospheric radial magnetic field therefore cannot be regarded as an independent driver of coronal evolution because a substantial fraction of that photospheric radial field is generated by the corona.
Furthermore, photospheric driving in numerical simulations introduces a more complex scenario for current systems above and below the photosphere. 
The proper physical coupling between convection zone and corona across the photosphere can be accounted for when the photosphere is data-driven with observations using the method of characteristics \citep{Tarr2024,Kee2025,Tarr2026}.

Collectively, these observations and our results challenge the implicit causal picture in which photospheric footpoint motions drive the coronal response and instead motivate a revised framework grounded in foundational electromagnetic principles, in which changes in nonlocal current systems are the cause of magnetic field imprints in the photosphere.  
In this framework, flux emergence, flux submergence, and, in particular, flux cancellation \citep{Aly2007} cease to be causal photospheric processes that ``trigger'' coronal mass ejections and instead become observable signatures of the underlying trigger -- the evolution of current systems in the convection zone and corona.

We conclude that the observations are most naturally explained as a consequence of current systems emerging through the photosphere, providing a physically simpler interpretation than one requiring photospheric driving to reproduce both the systematic alignment of these current systems and the observed scaling laws.
Together, these results provide compelling observational evidence for a direct physical connection between current systems above and below the photosphere and strongly support a scenario in which solar active regions are the observable manifestations of bifurcated magnetic flux ropes \citep{Schuck2022}, with part of the current system emerging through the photosphere while the remainder remains submerged below the surface. 
Furthermore, the systematic alignment of convection zone and coronal currents provides a natural explanation for the strong magnetic shear observed along PILs.
The universality and strict linearity of the fundamental scaling laws between these current systems reveals that the formation of active regions is governed by deterministic physical mechanisms.
Thus, the prevailing picture is one in which magnetoconvection in the solar interior generates current systems that remain tightly coupled as they emerge deterministically through the solar atmosphere and shape the magnetic structure of the solar corona above active regions.
%
%
%
%
\begin{acknowledgments}
C.D.J., P.W.S., and M.G.L. acknowledge support from the NASA Living With a Star (LWS) Focused Science Topic program under award NNH21ZDA001N-LWS, \lq\lq The Origin of the Photospheric Magnetic Field: Mapping Currents in the Chromosphere and Corona.\rq\rq\
C.D.J. acknowledges support from the NASA Heliophysics Supporting Research (HSR) program under award 80NSSC26K0296, \lq\lq Thermodynamic Modeling of Active Regions from Convection Zone to Corona.\rq\rq\
M.G.L. acknowledges support from the Office of Naval Research.
We also thank the referee for their helpful comments that improved the manuscript.
\end{acknowledgments}
%
%
%
%
\begin{contribution}
C.D.J. led the research and the writing of the manuscript. 
P.W.S. developed \CICCI{}. 
C.D.J. and P.W.S. designed the study and analyzed the HMI data using \CICCI{}, with input from M.G.L. 
C.D.J., P.W.S., and M.G.L. developed the chiral configurations of coronal magnetic structures used to interpret the HMI observations. 
All authors read, commented on, and edited the manuscript.
\end{contribution}
%
%
%
%
\facilities{NASA's Solar Dynamics Observatory/Helioseismic and Magnetic Imager \citep[SDO/HMI;][]{Pesnell2012, Scherrer2012}.}
%
%
%
%
\software{\texttt{C}arl's \texttt{I}ndirect \texttt{C}oronal \texttt{C}urrent \texttt{I}mager (\CICCI{}) is documented in the literature \citep{Schuck2022}, and the code is released under a NASA open source license and available for download at \href{https://git.smce.nasa.gov/cicci/}{https://git.smce.nasa.gov/cicci/}.
GNU Parallel \citep{Tange2011,Tange2024} was used to parallelize the processing of the SDO/HMI data.
}
%
%
%
%
\bibliography{bibliography}{}
\bibliographystyle{aasjournalv7.1}
%
%
%
%
\appendix
\restartappendixnumbering
\setcounter{section}{1}
%
%
%
%
\subsection{Symmetry Properties of $\mathcal{C}_\mathrm{p}$ and \\ Alternative Diagnostics of Magnetic Chirality}
\label{app:chirality}

The symmetry properties of the magnetic chirality diagnostic $\mathcal{C}_\mathrm{p}=(\boldsymbol{\hat{r}\, \times \,} \B_{\mathrm{P}}^{>})\cdot\BT/\mathrm{sgn}(\B_{\mathrm{P}\Surf}^{<}\cdot\B_{\mathrm{P}\Surf}^{>})$ are represented in Figure~\ref{fig:Building_Blocks}, demonstrating that the discrete symmetries of its mathematical expression are consistent with those of the underlying physics of the chiral configurations.
We emphasize that the symmetries of the chiral configurations correspond to discrete transformations between the distinct configurations that also involve changes in the directions of the current systems.

To detail these symmetry properties, we present a sequence of five parity transformations that takes the magnetic configuration from panel (a) of Figure~\ref{fig:Building_Blocks} through every other panel and back to panel (a). 
This sequence involves parity reversals of all three vectors $\BLT$, $\BGT$, and $\BT$, and all three possible types of moves in the table shown in Figure~\ref{fig:Building_Blocks} (horizontal, diagonal, and vertical):
\begin{align*}
(a)&\rightarrow(b): && \BLT\rightarrow-\BLT && \text{(horizontal)},\\[0.2mm]
(b)&\rightarrow(c): && \BGT\thetaarrow-\BGT && \text{(diagonal)},\\[1mm]
(c)&\rightarrow(d): && \BLT\rightarrow-\BLT && \text{(horizontal)},\\[0.2mm]
(d)&\rightarrow(b): && \BT\thetaarrow-\BT && \text{(vertical)},\\[1mm]
(b)&\rightarrow(a): && \BLT\rightarrow-\BLT && \text{(horizontal)}.
\end{align*}
\par
Starting with the configuration shown in panel~(a), the polarity inversion line (PIL) is associated with parallel current systems in the convection zone and corona ($\B_{\mathrm{P}\Surf}^{<}\cdot\B_{\mathrm{P}\Surf}^{>}<0$) and a left-handed coronal magnetic structure ($\mathcal{C}_\mathrm{p}<0$), characterized by $(\boldsymbol{\hat{r}\, \times \,} \B_{\mathrm{P}}^{>})\cdot\BT>0$.
Reversing the direction (parity) of $\BLT$ in panel (a) changes the relative alignment of the current systems from parallel to antiparallel ($\B_{\mathrm{P}\Surf}^{<}\cdot\B_{\mathrm{P}\Surf}^{>}>0$) and the magnetic chirality from left- to right-handed ($\mathcal{C}_\mathrm{p}>0$), producing the configuration shown in panel (b), with the PIL rotated by $180^\circ$ such that the positive polarity lies on the right. 
(The underlying physics is invariant under rotation.)

Second, starting with the configuration in panel~(b), reversing the direction of $\BGT$ again changes the relative alignment of the current systems - now from antiparallel back to parallel ($\B_{\mathrm{P}\Surf}^{<}\cdot\B_{\mathrm{P}\Surf}^{>}<0$). 
However, this transformation does not change the chirality because it also changes the sign of $(\boldsymbol{\hat{r}\, \times \,} \B_{\mathrm{P}}^{>})\cdot\BT$, and so the two sign changes cancel and $\mathcal{C}_\mathrm{p}$ remains positive. This transformation represents a diagonal move in Figure~\ref{fig:Building_Blocks} from panel (b) to (c).

Note that, while the parity transformation from panel (a) to (b) produces the exact configuration shown in panel (b), this second transformation reproduces only key characteristics of panel (c), namely parallel currents and right-handed chirality. 
To obtain the exact geometric configuration shown in panel (c), $\BT$ must also be rotated by an angle $2\theta$.
This is twice the angle $\theta$ (shown in orange in panel (b)) between $\BT$ and the convection zone current $\J^{<}$, which is directed along the PIL and generates $\BLT$.
Thus, $\theta$ is given by
\begin{align}
  \theta
  \equiv
  \arcsin\left(\frac{|\BT\cdot\BLT|}{|\BT||\BLT|}\right)
  \sim30^\circ.
\end{align}
The additional rotation of $\BT$, corresponding to $\theta \thetaarrow-\theta$, then produces the exact configuration in panel (c). 
Because this transformation involves an additional rotation of $\BT$, which does not change the character of the configuration in panel (c), we denote it with the symbol $\thetaarrow$.

Third, to traverse horizontally from panel (c) to (d) again requires a parity reversal of $\BLT$, as in the transformation from panel (a) to (b). 
This transformation directly produces the configuration in panel (d). 
It flips the parallel currents to antiparallel, preserves $(\boldsymbol{\hat{r}\, \times \,} \B_{\mathrm{P}}^{>})\cdot\BT$, and thus flips the chirality.

Fourth, reversing the direction of $\BT$ in panel (d) preserves the antiparallel alignment of the current systems ($\B_{\mathrm{P}\Surf}^{<}\cdot\B_{\mathrm{P}\Surf}^{>}>0$) but changes the magnetic chirality from left- to right-handed ($\mathcal{C}_\mathrm{p}>0$) because $(\boldsymbol{\hat{r}\, \times \,} \B_{\mathrm{P}}^{>})\cdot\BT$ changes sign.
This produces a configuration with the key characteristics (antiparallel currents and right-handed chirality) of panel (b), but not the exact geometric configuration. 
To obtain the exact geometric configuration while preserving these characteristics, an additional rotation $\theta\thetaarrow-\theta$ must be applied. 
This then produces the configuration shown in panel (b), representing a vertical move in Figure~\ref{fig:Building_Blocks}.

Fifth and finally, reversing the direction of $\BLT$ in panel (b) reverses the transformation performed in the first step and thus produces the configuration in panel (a).
This sequence demonstrates that every chiral configuration can be reached mathematically from any other, that the transformations are closed within the set of configurations in the table, and that all possible combinations of signs are represented.
Thus, the discrete symmetries of the table faithfully reflect the symmetry properties of $\mathcal{C}_\mathrm{p}$, providing a strong theoretical foundation for Figure ~\ref{fig:Building_Blocks} and establishing that the sign of $\mathcal{C}_\mathrm{p}$ unambiguously determines the coronal magnetic chirality.

This direct determination of magnetic chirality differs from the approach used in most observational studies, which instead rely on proxies for the handedness of the magnetic field, such as the force free parameter $\alpha_z=J_z/B_z$ \citep{Pevtsov1994,Longcope1998} or the vertical contribution to the current helicity density, $J_z B_z$ \citep{Abramenko1997,Pevtsov1999}.  
Although neither quantity $\alpha_z$ nor $J_zB_z$ inherently requires a force-free assumption for their calculation, interpreting their signs as representative of the sign of $\mathbf{J}\cdot\mathbf{B}$ is justified only under the force free assumption and is not generally valid for non-force-free magnetic fields.  
Indeed, flux emergence simulations have shown that $\alpha_z$ does not reliably recover the structure or handedness of emerging flux ropes \citep{Knizhnik2018}, likely because the photosphere is not force free. 
Consistent with this limitation, maps of $\alpha_z$ typically exhibit fragmented distributions of positive and negative values that do not identify a coherent dominant handedness.  
Alternative approaches infer the handedness from filament chirality \citep{Martin1992,Martin1994,Martin1998}, sigmoid morphology \citep{Rust1996,Canfield1999}, or the geometry of plasma draining sites during eruptions \citep{Chen2014,Ouyang2017}, but can be susceptible to misinterpretation and are limited to favorable viewing conditions or eruptive events.

\begin{figure*}
            \centering
            \includegraphics[width=\textwidth, trim = 0cm 0.cm 0cm 0.cm]{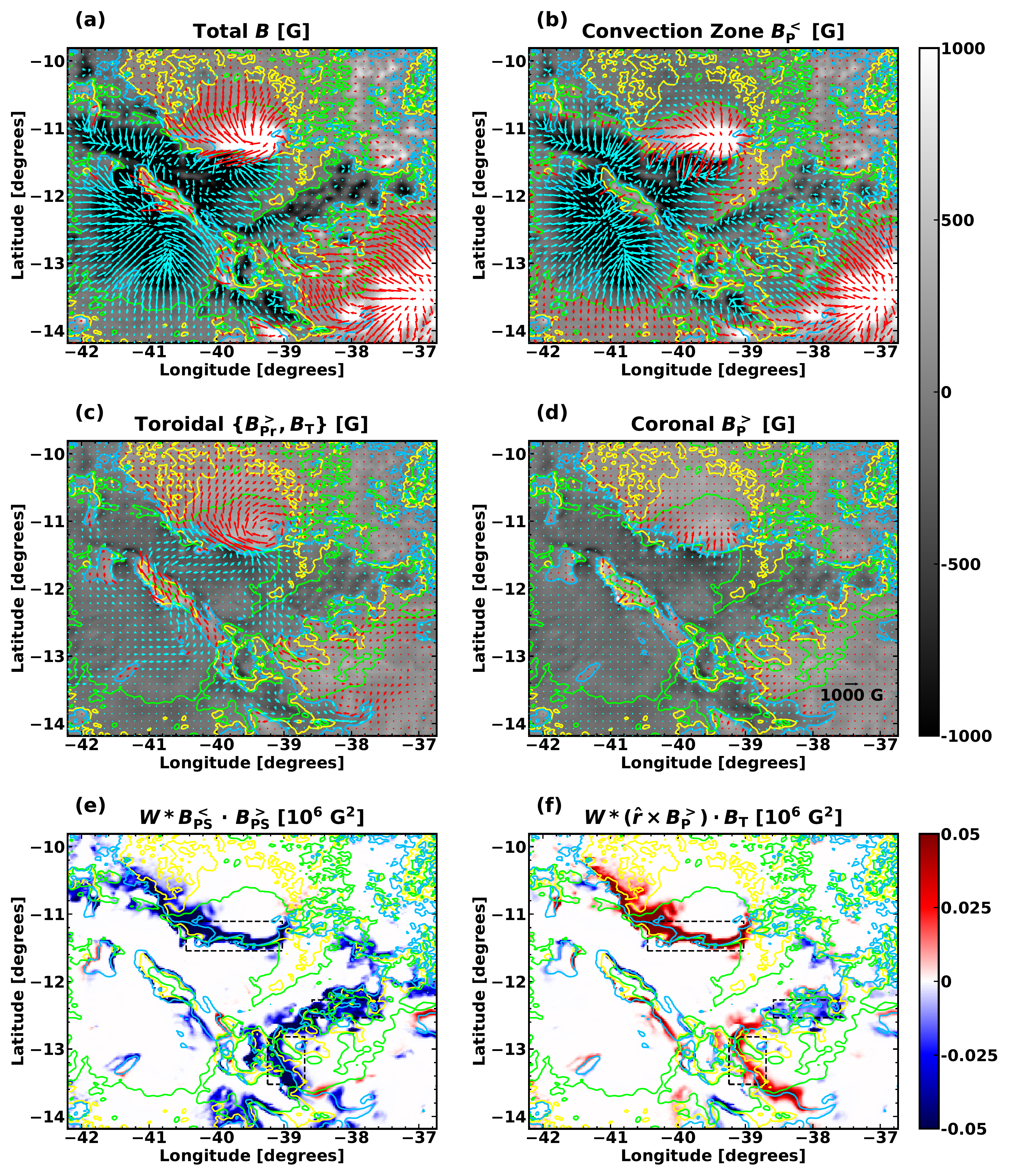}
            \caption{Panels (a)–(d): \CICCI{} decomposition of AR~11882 on 2023~October~27 at 18:47:56.732 TAI.
            Notation is the same as that in Figure~\ref{fig:AR12297_CICCI}.
            Panel (e): the coronal current is parallel to the convection zone current ($\B_{\mathrm{P}\Surf}^{<}\cdot\B_{\mathrm{P}\Surf}^{>}<0$) along both strong PILs.
            Panel (f): the coronal magnetic structure above the upper PIL has a left-handed chirality
            ($\mathcal{C}_\mathrm{p}=(\boldsymbol{\hat{r}\, \times \,} \B_{\mathrm{P}}^{>})\cdot\BT/\mathrm{sgn}(\B_{\mathrm{P}\Surf}^{<}\cdot\B_{\mathrm{P}\Surf}^{>})<0$), whereas
            the lower PIL has adjacent segments with left-handed ($\mathcal{C}_\mathrm{p}<0$) and right-handed chirality ($\mathcal{C}_\mathrm{p}>0$), highlighted by the two bounding boxes on that lower PIL.
            }            
            \label{fig:AR11882_CICCI}
\end{figure*}

\begin{figure*}
            \centering
            \includegraphics[width=\textwidth, trim = 0cm 0.cm 0cm 0.cm]{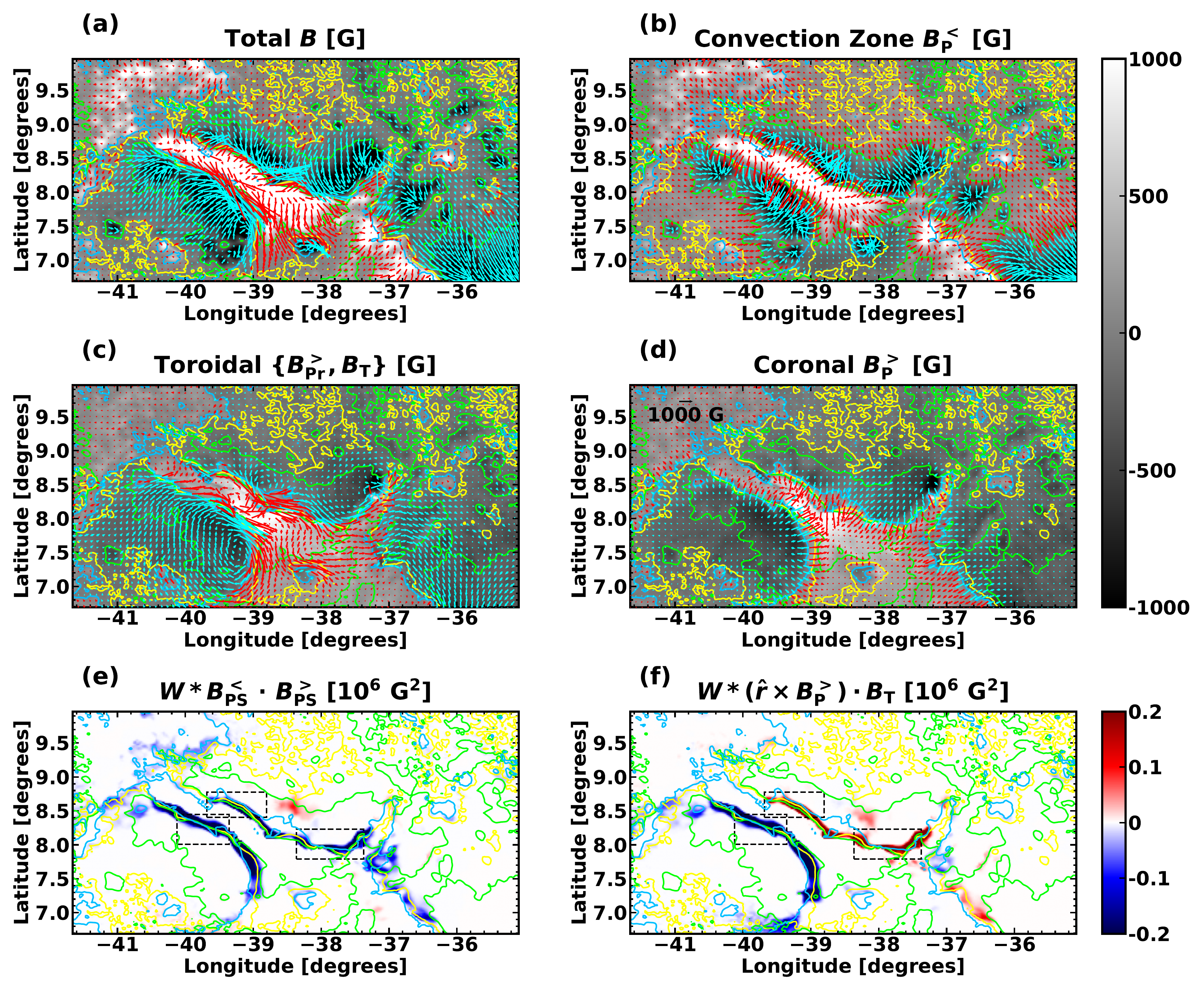}
            \caption{Panels (a)–(d): \CICCI{} decomposition of AR~11302 on 2011~September~25 at 18:48:01.306~TAI. 
            Notation is the same as that in Figure~\ref{fig:AR12297_CICCI}.
            Panel (e): the coronal current is parallel to the convection zone current ($\B_{\mathrm{P}\Surf}^{<}\cdot\B_{\mathrm{P}\Surf}^{>}<0$) along the two closely neighboring strong PILs.
            Panel (f): the coronal magnetic structures above these two PILs have opposite handedness, with $(\boldsymbol{\hat{r}\, \times \,} \B_{\mathrm{P}}^{>})\cdot\BT$ having opposite sign.
            The two bounding boxes along the left-handed PIL
            ($\mathcal{C}_\mathrm{p}=(\boldsymbol{\hat{r}\, \times \,} \B_{\mathrm{P}}^{>})\cdot\BT/\mathrm{sgn}(\B_{\mathrm{P}\Surf}^{<}\cdot\B_{\mathrm{P}\Surf}^{>})<0$) highlight a segment closely neighboring the right-handed PIL 
            ($\mathcal{C}_\mathrm{p}>0$) and a second more distant segment.
            }         
            \label{fig:AR11302_CICCI}
\end{figure*}

In contrast, $\mathcal{C}_\mathrm{p}=(\boldsymbol{\hat{r}\, \times \,} \B_{\mathrm{P}}^{>})\cdot\BT/\mathrm{sgn}(\B_{\mathrm{P}\Surf}^{<}\cdot\B_{\mathrm{P}\Surf}^{>})$ is derived directly from the \texttt{C}arl's \texttt{I}ndirect \texttt{C}oronal \texttt{C}urrent \texttt{I}mager (\CICCI{}) magnetic field decomposition  \citep{Schuck2022}, does not invoke the force free approximation, and provides a coherent diagnostic that is applicable to both eruptive and noneruptive active regions, as shown in Figure~\ref{fig:AR12297_CICCI} and the additional examples in Figures~\ref{fig:AR12673_CICCI}\,--\,\ref{fig:AR11302_CICCI}.
Furthermore, the observations presented in Figures~\ref{fig:AR11882_CICCI}\,--\,\ref{fig:AR11302_CICCI} reveal that individual PILs can contain adjacent segments of opposite chirality and that neighboring PILs can have opposite chirality.
These spatially complex chirality distributions are revealed unambiguously by the sign of $\mathcal{C}_\mathrm{p}$, but remain challenging to discern using the other observational diagnostics discussed above.
Across the 52 strong PILs analyzed (see Table~\ref{Table:ARs} for details), $\mathcal{C}_\mathrm{p}$ consistently produces a coherent signal along the PIL, even in the presence of complex active regions.
%
%
%
%
\subsection{Weighted Mean Quantities and Error Bars}
\label{app:means}

To calculate the weighted mean quantities and associated error bars shown in Figure~\ref{fig:Correlations}, each quantity, $f$,  was integrated over the bounding box enclosing each strong PIL using the weighting function $W$. 
Examples of these bounding boxes are shown as dashed boxes in Figure~\ref{fig:AR12297_CICCI} and Figures~\ref{fig:AR12673_CICCI}\,--\,\ref{fig:AR11302_CICCI}.
The weighted mean was calculated as
\begin{align}
    \langle f \rangle \, \, = \, \, \frac{\int W * f \, dA}{\int W \, dA},
\end{align}
and the corresponding weighted variance as
\begin{align}
    \sigma^2 \, \, = \, \, \frac{\int W * (f-\langle f \rangle )^2 \, dA}{\int W \, dA},
\end{align}
where the error bars correspond to the weighted standard deviation $\sigma$.
Linear slopes were then determined by fitting the weighted mean quantities using orthogonal distance regression \citep{Boggs1987}, which accounts for uncertainties in both variables.
The strength of the linear relationships was also quantified by calculating Pearson and Spearman correlation coefficients from the same weighted mean quantities.

The results presented in Figure~\ref{fig:Correlations} were obtained using $\sigma_W = 0.5$. 
We also evaluated the weighting function using $\sigma_W = 1.0$ and $\sigma_W=0.25$, obtaining nearly identical correlations and fitted slopes.  
Varying $\sigma_W$ produced changes in weighted mean values and their associated uncertainties that were inconsequential to the scaling laws between the ensembles of measured quantities.
Table \ref{Table:Correlations} summarizes the Pearson and Spearman correlation coefficients for the relationships between the magnitudes of $\BLT$, $\BT$ and $\BGT$ for $\sigma_W = 1.0, \, 0.5, \, \textrm{and} \, 0.25$, demonstrating that the results are not sensitive to the choice of $\sigma_W$.
%
%
%
%
\subsection{Linear Slopes of Individual Strong PILs}
\label{app:ind_slopes}

\begin{figure*}
            \centering
            \includegraphics[width=0.8\textwidth, trim = 0cm 0.cm 0cm 0.cm]{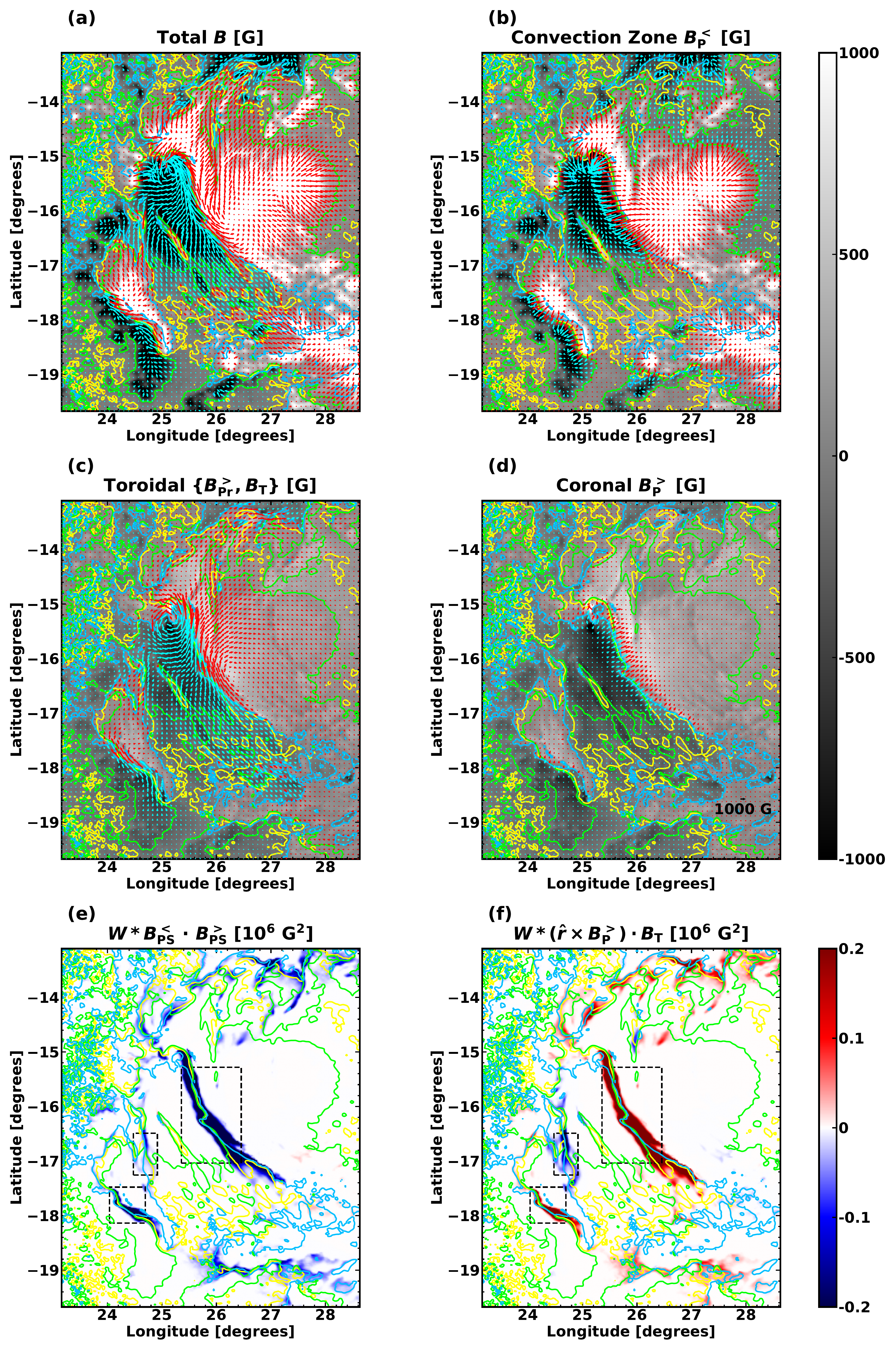}
            \caption{Panels (a)–(d): \CICCI{} decomposition of AR~12673 on 2017~September~5 at 18:48:03.873 TAI.
            Notation is the same as that in Figure~\ref{fig:AR12297_CICCI}.
            Panel (e): the coronal current is parallel to the convection zone current ($\B_{\mathrm{P}\Surf}^{<}\cdot\B_{\mathrm{P}\Surf}^{>}<0$) along all three strong PILs.
            Panel (f): the coronal magnetic structure above the upper and lower PILs has a left-handed chirality 
            ($\mathcal{C}_\mathrm{p}=(\boldsymbol{\hat{r}\, \times \,} \B_{\mathrm{P}}^{>})\cdot\BT/\mathrm{sgn}(\B_{\mathrm{P}\Surf}^{<}\cdot\B_{\mathrm{P}\Surf}^{>})<0$), whereas the central PIL has a right-handed chirality ($\mathcal{C}_\mathrm{p}>0$).
            }
            \label{fig:AR12673_CICCI}
\end{figure*}

\begin{figure*}
            \centering
            \includegraphics[width=\textwidth, trim = 0cm 0.cm 0cm 0.cm]{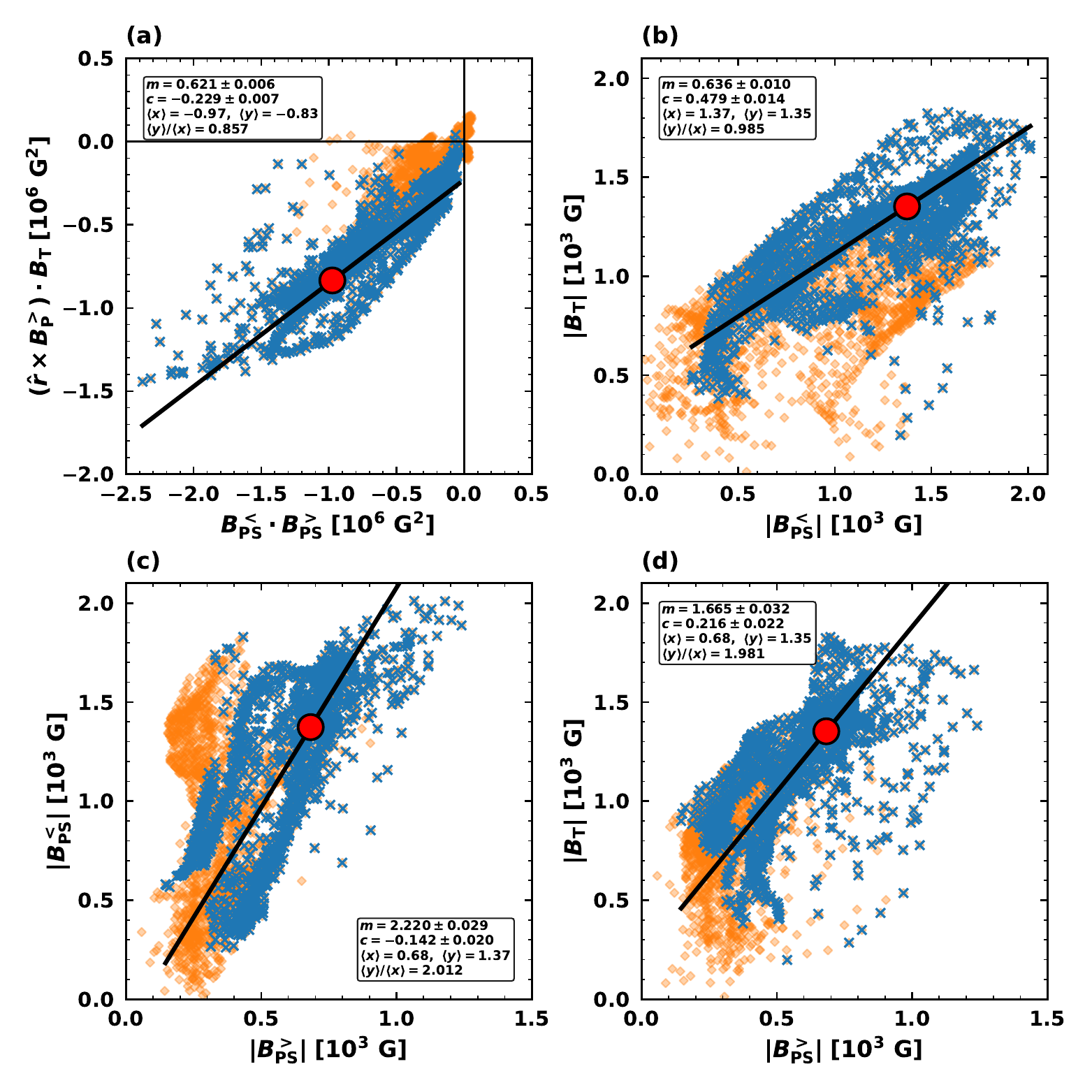}
            \caption{Scatter plots, linear slopes, and weighted mean quantities (red dots) for the strong PIL of AR~12297 shown in Figure~\ref{fig:AR12297_CICCI}.
            Orange diamonds represent all data points within the bounding box, while blue crosses indicate those with $W>0.01$, which dominate the weighted means.
            Panel (a):  the coronal magnetic structure above this PIL has a right-handed chirality
            ($\mathcal{C}_\mathrm{p}=(\boldsymbol{\hat{r}\, \times \,} \B_{\mathrm{P}}^{>})\cdot\BT/\mathrm{sgn}(\B_{\mathrm{P}\Surf}^{<}\cdot\B_{\mathrm{P}\Surf}^{>})>0$).
            The weighted least squares fits between each pair of $\BLT$, $\BT$, and $\BGT$ in panels (b)--(d) all have positive slopes.
            }
            \label{fig:AR12297_scatter}
\end{figure*}

\begin{figure*}
            \centering
            \includegraphics[width=\textwidth, trim = 0cm 0.cm 0cm 0.cm]{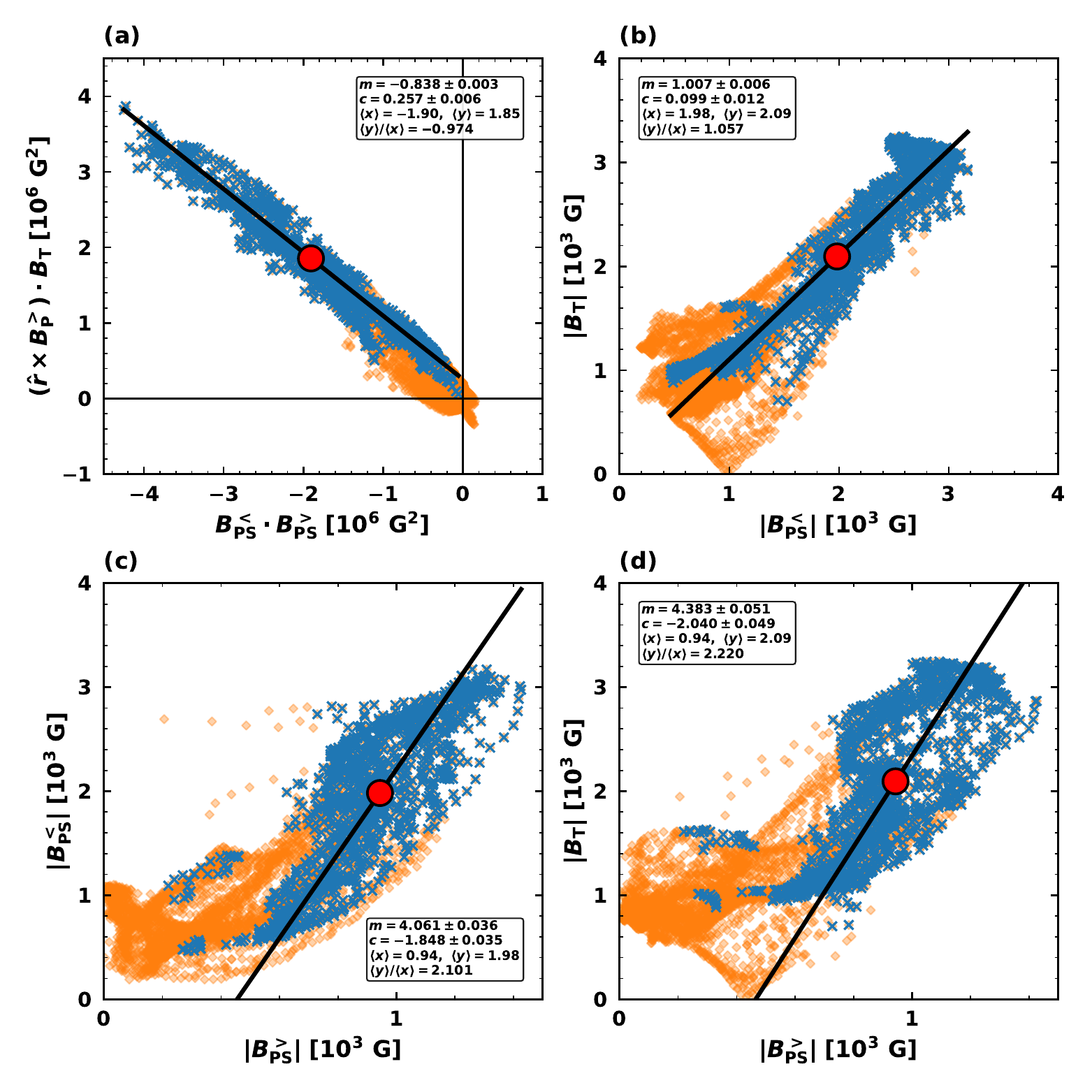}
            \caption{Scatter plots, linear slopes, and weighted mean quantities (red dots) for the upper strong PIL of AR~12673 shown in Figure~\ref{fig:AR12673_CICCI}.
            Notation is the same as that in Figure~\ref{fig:AR12297_scatter}.
            Panel (a):  the coronal magnetic structure above this PIL has a left-handed chirality 
            ($\mathcal{C}_\mathrm{p}=(\boldsymbol{\hat{r}\, \times \,} \B_{\mathrm{P}}^{>})\cdot\BT/\mathrm{sgn}(\B_{\mathrm{P}\Surf}^{<}\cdot\B_{\mathrm{P}\Surf}^{>})<0$). 
            The weighted least squares fits between each pair of $\BLT$, $\BT$, and $\BGT$ in panels (b)--(d) all have positive slopes.
            }
            \label{fig:AR12673_scatter}
\end{figure*}

Figures~\ref{fig:AR12297_scatter}\,--\,\ref{fig:AR12673_scatter} show scatter plots of the raw data for the strong PIL of AR~12297 shown in Figure~\ref{fig:AR12297_CICCI} and the upper strong PIL of AR~12673 shown in Figure~\ref{fig:AR12673_CICCI}, respectively. 
Orange diamonds represent all data points within these particular bounding boxes, whereas blue crosses indicate the subset with $W>0.01$, which dominates the calculation of the weighted mean quantities.  
The black line shows the weighted least squares fit to the raw data.  
(Note that orthogonal distance regression reduces to total least squares when the errors in the independent and dependent variables are assumed to be uncorrelated and to have equal, constant variances, assumptions we adopt here in the absence of error estimates for either variable.)
Red points denote the weighted mean quantities for the individual PILs, which are included in the ensemble of weighted means shown in Figure~\ref{fig:Correlations}.  
These weighted means lie on the weighted least squares fit to the data for each individual PIL and represent the corresponding ``centers of mass'' of the $W>0.01$ data distributions.

Thus, in addition to calculating the weighted means within the bounding boxes enclosing each strong PIL, we also fitted linear relationships to the data within each PIL, as shown in Figures~\ref{fig:AR12297_scatter}\,--\,\ref{fig:AR12673_scatter}.
Although the fitted slopes vary among individual PILs, they are broadly consistent with those obtained from the ensemble of weighted means.
Once the weighted mean quantities are determined, however, the weighted least squares fit for each individual PIL has only one remaining degree of freedom, specified by either the slope or the intercept.
The intercept is not always zero.
When it is zero, the slope of an individual PIL is identical to that calculated from the ensemble of weighted mean quantities. 
For nonzero intercepts, the slopes differ, but the slope of each individual PIL always has the same sign as that calculated from the ensemble.
Consequently, the relationships derived from the weighted mean quantities are representative of those measured for individual strong PILs and are not artifacts of aggregation associated with Simpson's paradox.
\par
\begin{figure*}
            \centering
            \includegraphics[width=\textwidth, trim = 0cm 0.cm 0cm 0.cm]{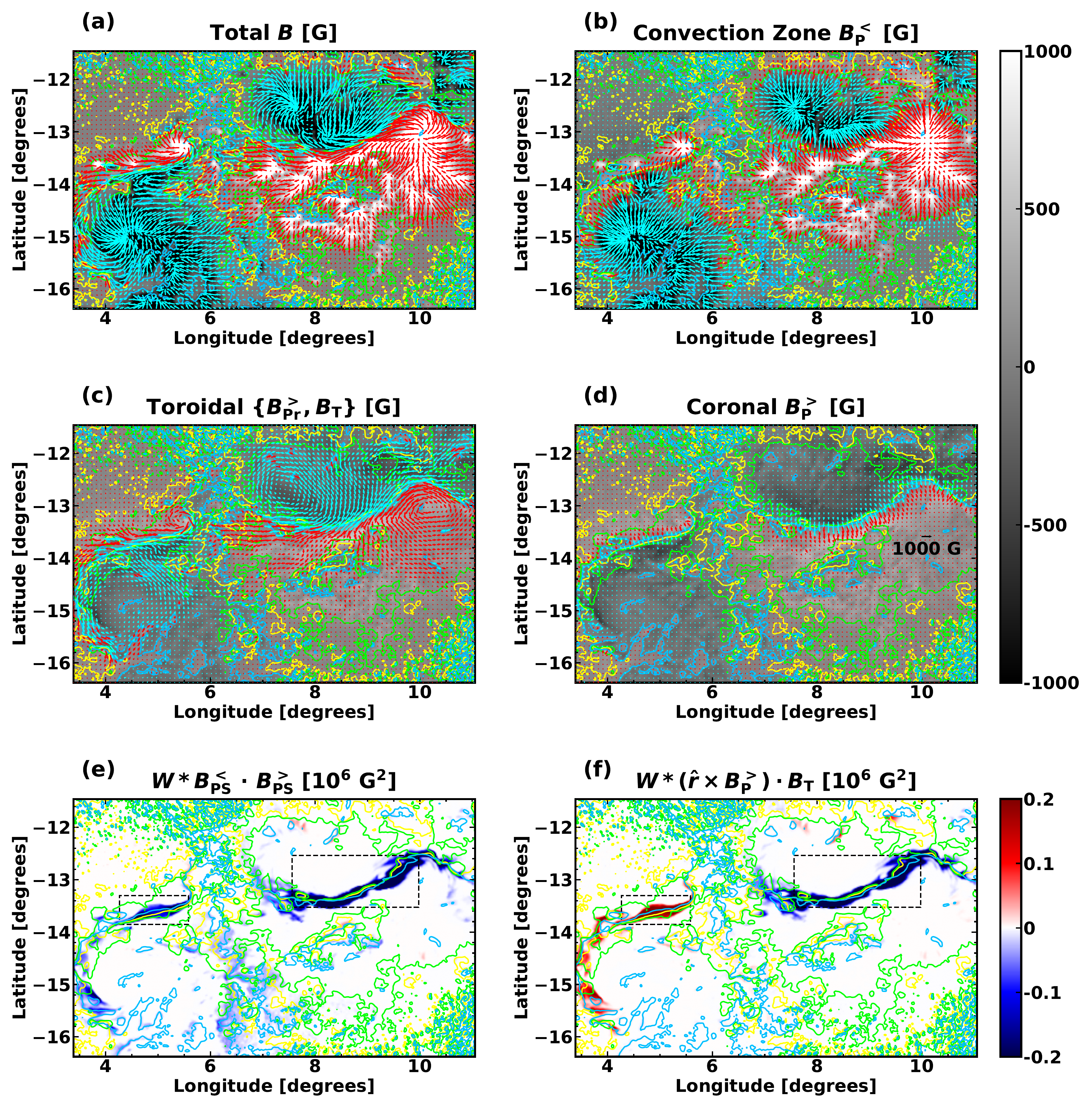}
            \caption{Panels (a)–(d): \CICCI{} decomposition of AR~11158 on 2011~February~14 at 18:47:53.661 TAI.
            Notation is the same as that in Figure~\ref{fig:AR12297_CICCI}.
            Panel (e): the coronal current is parallel to the convection zone current ($\B_{\mathrm{P}\Surf}^{<}\cdot\B_{\mathrm{P}\Surf}^{>}<0$) along both strong PILs.
            Panel (f): the coronal magnetic structures above these two PILs have opposite handedness, as indicated by the opposite signs of  $(\boldsymbol{\hat{r}\, \times \,} \B_{\mathrm{P}}^{>})\cdot\BT$.
            }
            \label{fig:AR11158_CICCI}
\end{figure*}
\begin{figure*}
            \centering
            \includegraphics[width=\textwidth, trim = 0cm 0.cm 0cm 0.cm]{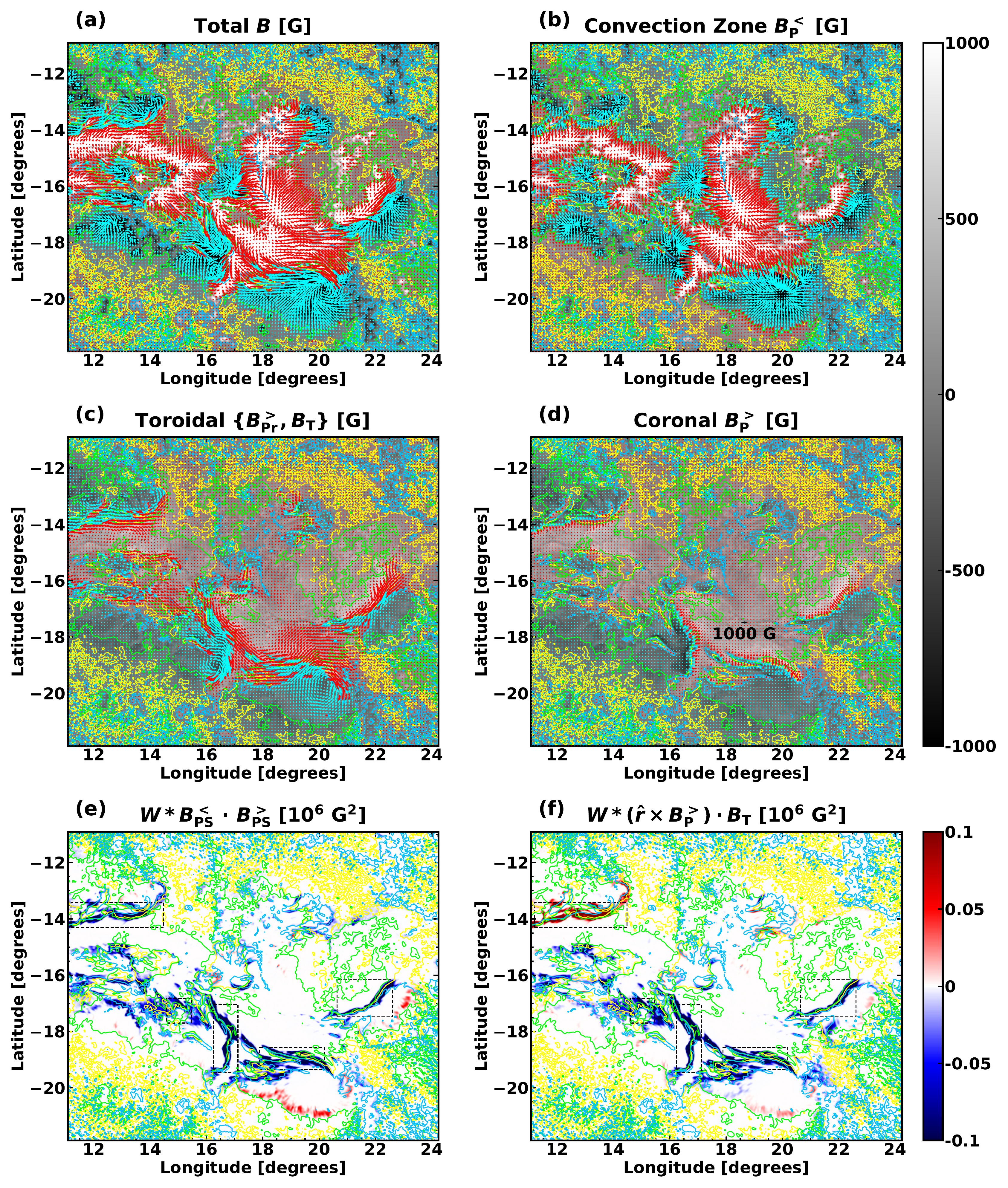}
            \caption{Panels (a)–(d): \CICCI{} decomposition of AR~13664 on 2024~May~8 at 16:36:04.646 TAI.  
            Notation is the same as that in Figure~\ref{fig:AR12297_CICCI}.
            Panel (e): the coronal current is parallel to the convection zone current ($\B_{\mathrm{P}\Surf}^{<}\cdot\B_{\mathrm{P}\Surf}^{>}<0$) along all strong PILs in this complex active region.
            Panel (f): the coronal magnetic structures above these PILs predominantly have right-handed chirality 
            ($\mathcal{C}_\mathrm{p}=(\boldsymbol{\hat{r}\, \times \,} \B_{\mathrm{P}}^{>})\cdot\BT/\mathrm{sgn}(\B_{\mathrm{P}\Surf}^{<}\cdot\B_{\mathrm{P}\Surf}^{>})>0$), but one PIL has left-handed chirality ($\mathcal{C}_\mathrm{p}<0$).
            }
            \label{fig:AR13664_CICCI}
\end{figure*}
\newpage
\begin{table*}
\centering
\caption{Bounding Boxes Defining the Strong PILs Analyzed in Each Active Region (AR).
Observation times correspond to the midpoint of the SDO/HMI observation interval in TAI (International Atomic Time).
Latitude and longitude bounds are specified as [minimum, maximum] in helioprojective angular coordinates.}
\label{Table:ARs}
\footnotesize
\begin{tabular}{cccc}
\hline
AR & Observation Time [TAI] & Latitude [degrees] & Longitude [degrees] \\
\hline
11158 & 2011.02.14\_18:47:53.661 & [4.263, 5.581] & [-13.853, -13.304] \\
      &                         & [7.559, 9.976] & [-13.523, -12.535] \\
\hline
11283 & 2011.09.06\_18:48:03.841 & [14.810, 16.567] & [7.020, 8.009] \\
\hline
11302 & 2011.09.25\_18:48:01.306 & [-40.122, -39.353] & [8.009, 8.448] \\
      &                         & [-39.683, -38.804] & [8.404, 8.778] \\
      &                         & [-38.364, -37.375] & [7.789, 8.228] \\
\hline
11305 & 2011.10.01\_18:48:00.448 & [9.426, 10.305] & [3.175, 3.504] \\
\hline
11339 & 2011.11.07\_18:47:55.376 & [-7.822, -7.273] & [15.918, 16.248] \\
      &                         & [-10.349, -8.591] & [15.655, 15.918] \\
      &                         & [-12.876, -11.887] & [16.687, 17.456] \\
      &                         & [-11.338, -10.679] & [17.017, 17.346] \\
      &                         & [-7.383, -6.064] & [15.149, 15.589] \\
\hline
11429 & 2012.03.06\_18:47:56.012 & [-35.068, -30.674] & [23.059, 23.608] \\
      &                         & [-33.970, -30.674] & [22.400, 22.839] \\
      &                         & [-36.826, -35.508] & [23.608, 24.707] \\
\hline
11515 & 2012.07.01\_18:48:08.221 & [-22.434, -20.566] & [-19.565, -19.236] \\
      &                         & [-21.885, -21.445] & [-19.851, -19.675] \\
      &                         & [-20.676, -18.699] & [-20.444, -20.115] \\
\hline
11520 & 2012.07.11\_18:48:08.182 & [-14.194, -11.118] & [-20.774, -19.016] \\
\hline
11675 & 2013.02.17\_18:47:54.037 & [-20.786, -20.566] & [18.225, 18.599] \\
\hline
11875 & 2013.10.21\_18:47:57.527 & [-23.643, -23.093] & [2.626, 3.175] \\
      &                         & [-21.006, -20.017] & [2.186, 2.626] \\
      &                         & [-19.688, -19.138] & [2.472, 2.955] \\
\hline
11882 & 2013.10.27\_18:47:56.732 & [-40.452, -39.023] & [-11.546, -11.107] \\
      &                         & [-38.584, -37.595] & [-12.535, -12.271] \\
      &                         & [-39.243, -38.694] & [-13.523, -12.820] \\
\hline
11890 & 2013.11.05\_18:47:55.592 & [-46.604, -45.945] & [-15.940, -14.622] \\
\hline
11944 & 2014.01.06\_18:47:51.591 & [-22.764, -22.104] & [-10.447, -9.678] \\
      &                         & [-20.347, -19.578] & [-7.481, -7.152] \\
      &                         & [-18.809, -17.161] & [-6.493, -4.735] \\
      &                         & [-17.161, -16.458] & [-4.076, -3.197] \\
      &                         & [-22.214, -21.226] & [-9.459, -9.019] \\
      &                         & [-20.237, -18.809] & [-6.932, -6.273] \\
\hline
11967 & 2014.02.01\_18:47:52.624 & [-23.533, -22.874] & [-8.580, -7.701] \\
      &                         & [-20.940, -19.468] & [-8.360, -7.701] \\
      &                         & [-21.226, -20.347] & [-6.822, -5.614] \\
      &                         & [-17.710, -15.842] & [-5.833, -4.295] \\
      &                         & [-21.335, -21.006] & [-5.394, -4.295] \\
\hline
12158 & 2014.09.08\_18:48:03.536 & [-31.553, -30.784] & [7.240, 8.338] \\
      &                         & [-31.882, -31.113] & [9.217, 9.547] \\
\hline
12192 & 2014.10.20\_18:47:57.742 & [-40.562, -37.485] & [-17.368, -16.050] \\
\hline
12297 & 2015.03.15\_18:47:57.117 & [28.652, 29.531] & [-12.864, -11.326] \\
\hline
12403 & 2015.08.26\_18:48:05.120 & [41.506, 45.681] & [-19.675, -19.236] \\
      &                         & [43.484, 44.802] & [-18.687, -18.247] \\
\hline
12673 & 2017.09.05\_18:48:03.873 & [25.356, 26.455] & [-17.039, -15.281] \\
      &                         & [24.038, 24.697] & [-18.137, -17.478] \\
      &                         & [24.478, 24.917] & [-17.258, -16.489] \\
\hline
13664 & 2024.05.08\_16:36:04.646 & [20.632, 22.610] & [-17.478, -16.160] \\
      &                         & [11.184, 14.480] & [-14.292, -13.413] \\
      &                         & [17.886, 20.193] & [-19.346, -18.577] \\
      &                         & [16.238, 17.117] & [-19.456, -17.039] \\
      &                         & [14.590, 15.469] & [-17.698, -16.819] \\
\hline
\end{tabular}
\end{table*}
\begin{table*}
\centering
\caption{Correlation Coefficients for Different Values of the Weighting Function Parameter $\sigma_W$.
Pearson ($r$) and Spearman ($\rho$) correlation coefficients are listed for the relationships between the magnitudes of $\BLT$, $\BT$ and $\BGT$.
All correlations are statistically significant ($P<10^{-7}$).
}
\label{Table:Correlations}
\centering
\small
\begin{tabular}{ccccccc}
\toprule
&
\multicolumn{2}{c}{$|\BT|$ and $|\BLT|$} &
\multicolumn{2}{c}{$|\BT|$ and $|\BGT|$} &
\multicolumn{2}{c}{$|\BLT|$ and $|\BGT|$} \\
\cmidrule(lr){2-3}
\cmidrule(lr){4-5}
\cmidrule(lr){6-7}
$\sigma_W$
& Pearson $r$ & Spearman $\rho$
& Pearson $r$ & Spearman $\rho$
& Pearson $r$ & Spearman $\rho$ \\
\midrule
1.0  & 0.884 & 0.825 & 0.796 & 0.784 & 0.770 & 0.726 \\
0.5  & 0.884 & 0.846 & 0.805 & 0.794 & 0.780 & 0.738 \\
0.25 & 0.873 & 0.829 & 0.811 & 0.802 & 0.764 & 0.723 \\
\bottomrule
\end{tabular}
\end{table*}
%
%
%
%
\end{document}